\documentclass[aoas,preprint]{imsart}

\RequirePackage{amsthm,amsmath,amsfonts,amssymb,mathtools}
\RequirePackage[authoryear]{natbib}
\usepackage{color,graphicx,tikz,booktabs,enumitem,framed,subcaption}
\RequirePackage[colorlinks,citecolor=blue,urlcolor=blue]{hyperref}

\renewcommand{\vec}[1]{{\boldsymbol{#1}}}

\startlocaldefs

\endlocaldefs

\begin{document}

\begin{frontmatter}
\title{Developing accurate risk prediction models using biased electronic health record data}
\runtitle{developing accurate risk prediction models}

\begin{aug}
\author[A]{\fnms{Le}~\snm{Wang}\ead[label=e1]{le.wang@lmu.edu}}
\and
\author[B]{\fnms{Sae-Hwan}~\snm{Park}} 
\and
\author[B]{\fnms{Anne Marie}~\snm{McCarthy}} 
\and
\author[B]{\fnms{Jinbo}~\snm{Chen}\ead[label=e2]{jinboche@pennmedicine.upenn.edu}}
\address[A]{Department of Mathematics, Statistics and Data Science,
	Loyola Marymount University,}{\printead[presep={\ }]{e1}}

\address[B]{Department of Biostatistics, Epidemiology and Informatics, 
	University of Pennsylvania,}{\printead[presep={\ }]{e2}}
\end{aug}

\begin{abstract}
Risk prediction models using electronic health record (EHR) data can enable timely, personalized care by identifying high-risk patients early, but EHR data often lack key predictors since they are collected for clinical, not research, purposes. To improve risk assessment, it is beneficial to incorporate risk predictors from external sources. To evaluate the added value of external predictors, we compare prediction accuracy metrics between models using only EHR predictors and those including both EHR and external predictors. Yet biased evaluation may occur if the source data do not represent the target population. To address this issue, a semiparametric method was developed that assumes the availability of a base model generating unbiased risk estimates in the target population using only EHR predictors. It ensures calibration of the enriched model by using risk estimates from the base model as constraints during likelihood maximization. However, prediction accuracy of the resultant model depends on the extent to which the sample data deviate from the target population. To this end, we developed a matching approach that selects a subset of the external source data resembling the target population. We then apply the constrained maximum likelihood method to the matched sample to derive the risk prediction model. While maintaining calibration, our method achieves greater prediction accuracy for evaluation of the external predictors. We assessed our proposed method via simulations and an application to a breast cancer study using Penn Mammography Cohort data. 
\end{abstract}


\end{frontmatter}

\section{Introduction}
Risk prediction models using Electronic Health Record (EHR) data, empower healthcare providers to identify high-risk patients early, enabling timely and personalized interventions that improve patient outcomes and optimize the allocation of healthcare resources. However, because EHR data are primarily collected for clinical rather than research purposes, they may lack crucial variables needed for accurate risk prediction \citep{weiskopf2013}. To improve risk assessment using EHR data, it is often beneficial to incorporate predictors from external sources. For example, to assess the risk of breast cancer, conventional risk predictors such as age at first live birth and age at menarche in the Breast Cancer Risk Assessment Tool (BCRAT, \cite{gail1989}) have been well calibrated among US Caucasian women \citep{bondy1994, costantino1999, rockhill2001, spiegelman1994}, referred to as the target population, but additional risk predictors such as the percent mammographic density are only available in Penn Mammography Cohort at the University of Pennsylvania \citep{verma2022}. To assess the added value of the external risk predictors, researchers usually compare risk prediction accuracy of models using only the conventional predictors to those incorporating both conventional and external predictors. 

The study sample from the external source, however, may not represent the target population because of its sampling or recruitment mechanism, leading to discrepancy in both the distribution of risk predictors and their association with the outcome \citep{debray2015, pfeiffer2022, salvatore2024}. For example, participants in Penn Mammography Cohort are primarily recruited from the Penn Medicine health system, which primarily serves the surrounding region. This may introduce geographic biases related to healthcare access, environmental exposures, and socioeconomic status. Moreover, because enrollment is limited to individuals seeking care at Penn Medicine, the cohort may overrepresent women with preexisting health conditions. As a result, its demographic and other breast cancer risk factor profiles may not reflect those of the U.S. Caucasian women population. Biased evaluation of the external predictors may occur if such sampling biases are simply ignored \citep{debray2015, grill2017, pfeiffer2022}. To address this issue, \citet{cao2024} proposed a constrained maximum likelihood (CML) method that assumes the availability of a base model well calibrated to the target population using only conventional predictors. This base model provides unbiased risk estimates to serve as constraints in the estimation of association parameters in the enriched prediction model that incorporates additional predictors available only in the study sample. By enforcing alignment between the average risk estimates of the enriched model and those of the base model through constrained likelihood maximization, the method preserves calibration of the enriched model to the target population.

However, good calibration is only part of the story. Calibration refers to the agreement between predicted risks and observed outcome incidences. A well-calibrated model does not necessarily have good prediction accuracy, which reflects the model’s ability to discriminate cases from controls \citep{alba2017}. Prediction accuracy is typically measured using metrics such as the true positive rate, positive predictive value, and the area under the Receiver Operating Characteristic (ROC) curve. The greatest possible accuracy improvement due to additional predictors measured by area under the ROC curve (AUC) is achieved when the prediction model describes the true underlying relationship between the outcome and risk predictors \citep{mcintosh2002}. The CML method maintains good calibration of the risk prediction model, but its ability to reduce estimation bias in regression coefficients of the model depends on the extent to which the study sample deviate from the target population. When the deviation is large, CML may fail to adequately correct estimation bias and thus result in biased evaluation of prediction accuracy. While maintaining good calibration, our {\it goal} is to achieve greater prediction accuracy when evaluating additional predictors using biased source data. To address this challenge, we propose a sampling scheme that selects a subset of the external source data resembling the target population.

One promising direction comes from observational studies, where propensity score matching (PSM) has been widely used to reduce selection bias due to confounding and to improve comparability between groups \citep{rosenbaum1983}. PSM estimates the effect of a treatment or exposure by comparing treated and untreated groups with different baseline covariates when random assignment is not possible.
The propensity score is the probability that an individual receives the treatment given their observed covariates and is typically estimated using a logistic regression model \citep{rosenbaum1983, austin2011}. Propensity score matching then pairs each treated individual with one or more untreated individuals who have similar propensity scores. It creates a balanced sample where the distribution of covariates is similar between treated and untreated groups, simulating features of a randomized experiment \citep{austin2011, rubin2001,stuart2010}. The goal is to make the groups comparable so that any difference in outcomes can be more confidently attributed to the treatment rather than to confounding variables \citep{austin2011}.

We draw inspiration from PSM to select a subset of the external source data of which the distribution of the predictors closely resembles that of the target population. To accomplish this, we conceptualize the combined target and source data as forming a super population, where individuals from the target population are treated, and those from the source data are untreated. We estimate propensity scores as the probability of being in the target population (i.e., receiving the ``treatment'') given the conventional predictors. We then draw a random sample from the target population and match each individual in the sample with one from the source data who has the closest propensity score, resulting in a matched source subset that more resembles a random sample from the target population. We then apply CML on the matched source data to estimate the enriched risk prediction model \citep{cao2024}. This matching-based sampling strategy, combined with CML, provides a practical framework for improving risk prediction when working with biased source data.

The rest of the paper is organized as follows. We develop the propensity score matching approach in section~\ref{methods}. We assess our proposed method in various biased sampling scenarios via simulations in section~\ref{simulations} and apply it to a breast cancer study using Penn Mammography Cohort data in section~\ref{real}. We provide final remarks in section~\ref{discussion}.

\section{Methods}
\label{methods}
\subsection{Notation}
Let $Y$ denote a binary outcome variable with $Y=1$ indicating a case and $Y=0$ a control. Let $\vec{X}$ denote the vector of conventional risk predictors for outcome $Y$, and $\vec{Z}$ the vector of the new external risk predictors.
Model~(\ref{truemodel}) describes the underlying relationship between outcome $Y$ and predictors $\vec{X}$ and $\vec{Z}$ in the target population $\mathcal{P}$, i.e.,
\begin{equation}
\label{truemodel}
g\left( \vec{\beta}; \vec{X},\vec{Z} \right) \coloneqq P_{\beta}(Y=1|\vec{X},\vec{Z})=
=\frac{\text{exp}\{ \beta_0+\vec{\beta}^T_1 \vec{X} + \vec{\beta}^T_2 \vec{Z}\}}{1+\text{exp}\{{\beta}_0+{\vec{\beta}^T_1} \vec{X} + \vec{\beta}^T_2 \vec{Z}\}},
\end{equation}
where $\vec{\beta}=(\beta_0, \vec{\beta}_1^T, \vec{\beta}_2^T)^T$ are the unknown parameters of interest.
Let $\varphi(\vec{X})$ denote a base model that relates $Y$ to conventional predictors $\vec{X}$, which has been well calibrated to the target population $\mathcal{P}$. Data $(Y_i, \vec{X}_i^T, \vec{Z}_i^T)$, $i=1, 2,..., N_s$, are observed in a random sample of size $N_s$ from a source population $\mathcal{P}_S$. The new predictors in vector $\vec{Z}$ are only available in the source data, which may not be representative of the target population. A parametric function $f_\vec{\tau}(\vec{Z}|\vec{X})$ models the conditional distribution of $\vec{Z}$ given $\vec{X}$ and is assumed to hold in both target and source populations, where $\vec{\tau}$ denotes the vector of parameters governing this distribution.    
We make a practical assumption that probability distribution of $\vec{X}$ in the target population, denoted by $\delta(\vec{X})$, is known. For example, the National Health Interview Survey is a common source to obtain the distribution of conventional predictors in BCRAT (Centers for Disease Control and Prevention).
Let $\pi(\vec{X})$ denote the distribution of $\vec{X}$ in the source data that is allowed to differ from $\delta(\vec{X})$ in the target population. Let $\vec{\theta}=(\vec{\beta}^T, \vec{\tau}^T)^T$ denote all unknown parameters.

\subsection{Constrained Maximum Likelihood Method}
The new predictors are only available in the source data, but when the source data are a biased sample of the target population, directly fitting model~(\ref{truemodel}) will result in biased risk estimates. To address this issue, we apply the constrained maximum likelihood method \citep{cao2024}. The key idea is to force the working model $g( \hat{\vec{\beta}}; \vec{X},\vec{Z})$ fitted to the source data to predict as well as the well-calibrated base model $\varphi(\vec{x})$ in the target population by using the risk estimates from $\varphi(\vec{x})$ as constraints in likelihood maximization.  The log-likelihood function of the observed data $(Y_i, \vec{X}_i^T, \vec{Z}_i^T)$, $i=1, 2,..., N_s$, is expressed as
	\begin{equation*}
		l(\vec{\theta}) \coloneqq \sum_{i=1}^{N_s}\text{log}\left[ \dfrac{\text{exp}\{Y_i(\beta_0+\vec{\beta_1}^T\vec{X}_i+\vec{\beta_2}^T\vec{Z}_i)\} }{1+\text{exp}(\beta_0+\vec{\beta_1}^T\vec{X}_i+\vec{\beta_2}^T\vec{Z}_i)} f_{\vec{\tau}} (\vec{Z}_i | \vec{X}_i) \right],
		\end{equation*}
 where the marginal distribution of $\vec{X}$ does not depend on parameters in $\vec{\theta}$ and is assumed known; therefore its distribution is omitted. Then the constraints are formed as follows. First, categorize the predicted risk based on $\varphi(\vec{X})$ in the target population $\mathcal{P}$ into $I$ intervals $(a_r,b_r), \ r=1,...,I$, with $a_1$ being the minimum of $\varphi(\vec{X})$ and $b_I$ being the maximum. Then for each risk interval, we calculate the average risk predicted by $\varphi(\vec{X})$ in $\mathcal{P}$,
 \[ 
 P(Y=1|a_r<\varphi(\vec{X}) \leq b_r), 
 \] 
as
\[
p_r^e \coloneqq 
\dfrac{\int_{a_r<\varphi(\vec{x})\leq b_r} \varphi(\vec{x}) \delta(\vec{x})\,d\vec{x}}{ \int_{a_r<\varphi(\vec{x})\leq b_r} \delta(\vec{x})\,d\vec{x}}, 
\quad r = 1, \dots, I.
\]
The superscript in $p_r^e$ indicates that the base model $\varphi(\vec{X})$ and thus the predicted average risks are obtained externally to the observed source data.
Lastly, express the constraints as
\begin{equation}
\label{constraints}
\left|  \dfrac{\int_{a_r<\varphi(\vec{x})\leq b_r} \int_{\vec{z}}g(\vec{\beta};\vec{x},\vec{z}) \delta(\vec{x}) f_{\tau} (\vec{z}\mid\vec{x})\,d \vec{z}\,d\vec{x}}{ \int_{a_r<\varphi(\vec{x})\leq b_r} \delta(\vec{x})\,d\vec{x}} - p_r^e \right| \leq d_r\cdot p_r^e
\end{equation}
where $\vec{d}=(d_1,...,d_I)$ is a vector of tolerance for difference. The constraints ensure that the estimated average risks under the working model $g(\hat{\vec{\beta}};\vec{x},\vec{z})$ remain close to those from $\varphi(\vec{X})$ in the target population, with differences restricted to being within a small percentage of the unbiased $p_r^e$. The final step is to maximize likelihood $l(\vec{\theta})$ subject to constraints~(\ref{constraints}).

\subsection{Propensity Score Matching Approach}
\label{sec:PSM}
By applying CML, the enriched risk prediction model maintains good calibration to the target population. However, when there is substantial deviation between the source data and the target population, CML alone cannot correct the significant estimation bias in the regression coefficients of the model \citep{cao2024},  which may lead to low prediction accuracy.
The greatest possible prediction accuracy, measured by AUC, is achieved when the working model is the true underlying model that relates the outcome to all predictors \citep{mcintosh2002}.
Therefore, we propose a new matching method to select a subset from the source data whose distribution of all predictors is close to that in the target population, reasonably simulating a random sample from the population (Rubin, 2001). To implement the matching approach, we require a random sample of size $N_t$ from the target population. If only summary-level information such as the distribution of conventional predictors $\vec{\delta}(\vec{X})$ is available for the target population as is the case with BCRAT, we generate a synthetic sample from the target population based on this information.  We implement this propensity score based matching scheme in the following steps.
\begin{enumerate}
\item[1.] Combine the target data (of size $N_t$) and the source data (of size $N_s$) to form a full sample. Create an indicator variable $R$ as
\[
R =
\begin{cases} 
	1, & \text{if target data;} \\
	0, & \text{if source data.}
\end{cases}
\]
Conceptualize individuals with $R=1$ as treated and $R=0$ as untreated.
\item[2.]  Fit the following logistic regression model in the full sample:
\begin{equation}
\label{psm}
\text{logit} P(R=1|\vec{X}) = \alpha_0 +  \vec{\alpha}^T_1 \vec{X}.
\end{equation}
\item[3.] Calculate the propensity score, $\widehat P(R=1|\vec{X})$, based on model~(\ref{psm}) for each observation in the full sample. This is an estimated probability that an observation is in the target data (i.e., receives the ``treatment'') given one's conventional predictors $\vec{X}$. 
\item[4.] Randomly select $n$ observations from the target data. 
\item[5.] Match each selected target unit with a source unit that has the closest propensity score without replacement (Rosenbaum and Rubin, 1983). Then the matched source data have similar distributions of $\vec{X}$ to those in the target population. Note that we assume the conditional distribution of  new predictors $\vec{Z}$ given conventional predictors $\vec{X}$ is the same in both target and source data. Therefore, with the distribution of $\vec{X}$ matched, the marginal distribution of $\vec{Z}$ is also similar between the target and source data.  
\item[6.] Fit model~(\ref{truemodel}) on the $n$ matched source data using the constrained maximum likelihood method to estimate the regression coefficients.
\end{enumerate}

\subsection{Software Implementation}
We implemented the proposed methodology in Risk Bridge, an open-source Python package for developing binary risk prediction models when source and target populations differ in their covariate distributions and association with the outcome \citep{park2026}. The package implements the proposed propensity score matching and constrained maximum likelihood procedures, together with standard maximum likelihood analyses for comparison. It supports both simulation studies and analyses of user-supplied data, including estimation of propensity scores, construction of matched source samples, fitting of the enriched risk model under the calibration constraints in inequality (2), and evaluation of prediction performance. The constrained optimization procedure uses a standard maximum likelihood fit to obtain starting values, followed by numerical constrained optimization. Convergence and constraint-feasibility diagnostics are retained with the fitted results.

Risk Bridge also provides functions for evaluating calibration and prediction accuracy, including calibration-in-the-large, calibration slope, observed-to-expected ratio, Brier score, AUC, true positive rate, positive predictive value, and true negative rate. Analyses can be conducted through either a Python application programming interface or a command-line interface, and the package records analysis settings, random seeds, optimization diagnostics, and software-environment information to facilitate reproducibility. Version 1.0.5 of the software is archived on Zenodo \citep{park2026}, and the source code and documentation are publicly available through the Risk Bridge project repository and documentation website.

\section{Plasmode Simulations}
\label{simulations}
\subsection{Generate Data}
In this section, we conducted plasmode simulations based on the BCRAT model to evaluate the performance of the proposed PSM approach. 
First, we generated $N_t=50,000$ values of each conventional predictors $X_1$, $X_2$, $X_3$, and $X_4$ in the synthetic target population according to BCRAT presented in Table~\ref{setting} \citep{cao2024}. Predictors $X_1$ and $X_2$ were generated from two multinomial distributions, with $X_1$ taking values $0, 1, 2, \text{or } 3$, and $X_2$ taking values $0, 1, \text{or } 2$. Predictors $X_3$ and $X_4$ were generated from Poisson distributions with means 0.3 and 0.2, respectively, and were categorized into 0, 1, or $\geq 2$.
Second, we generated the new predictor $Z$, percent mammographic density, conditional on conventional predictors from a log normal distribution $\text{log}Z \sim N(\mu, \sigma^2)$ with mean $\mu=\tau_0+\tau_1X_1+\tau_2X_2+\tau_3X_3+\tau_4X_4$ and variance $\sigma^2$, truncated to $(-\infty, 0)$. Let $\vec{\tau}=(\tau_0, \tau_1, \tau_2, \tau_3, \tau_4, \sigma^2)$ denote the parameter vector and we set $\vec{\tau}=(-2, 0.1, -0.1, 0.1, 0.1, 0.6^2)$ in simulations.
We then discretized $Z$ into 10 equal-width intervals ranging from $(0, 0.1)$ to $(0.9, 1)$, with each interval assigned an integer value from 0 to 9, denoted as $Z^c$.
The outcome variable $Y$ was generated based on the following model
\begin{equation}
	\label{sim_model}
\text{logit} P(Y=1|\vec{X}, \vec{Z}) = \beta_0+\beta_{x_1}X_1+\beta_{x_2}X_2+\beta_{x_3}X_3+\beta_{x_4}X_4+\beta_{z^c}Z^c,
\end{equation}
where $\beta_{x_1}=-0.5$, $\beta_{x_2}=0.4$, $\beta_{x_3}=0.3$, and $\beta_{x_4}=0.65$, simulating various effect sizes of conventional predictors.
We considered different effect sizes for the new predictor $Z$ corresponding to $\beta_{z^c}=0.1, 0.5, \text{or } 0.9$. The intercept $\beta_0$ was set to achieve the outcome prevalence of $0.1$. Finally, we considered the following three scenarios to generate the source data of size $N_s=20,000$.
\begin{itemize}
\item[Scenario 1:] The source data were generated identically to the target population, simulating a random sample from the population.
\item[Scenario 2;] Conventional predictors in  vector $\vec{X}$ followed different distributions from those in the target population (Table~\ref{setting}). Outcome $Y$ was generated using the same parameters in model~(\ref{sim_model}) except with a different intercept, simulating a scenario where the prevalence of $Y$ differed between the two data sources. More specifically, we used $\beta_0+0.70$ as the intercept in the source data.
\item[Scenario 3:] Marginal distribution of $\vec{X}$ and all regression coefficients in model~(\ref{sim_model}) differed between the target and source data (Table~\ref{setting}), with all association parameters in the source data being 1.2 times greater than those in the target population.
\end{itemize}

\begin{table}[h]
	\begin{center}
		\caption{Synthetic Data Settings}
		\label{setting}
		\begin{tabular}{c l l l  }
			\toprule
			& BCRAT & Target Population & Source Data (Scenario 2 and 3)\\ \midrule
			$X_1$ & Age at first live birth (year) & Multinomial & Multinomial  \\ 
			& $<20$ & 0.20 & 0.05 \\ 
			& $20-24$ & 0.36 & 0.16 \\ 
			& $25-29$ & 0.34 & 0.56 \\ 
			& $\geq 30$ & 0.10 & 0.23 \\ \midrule
			$X_2$ & Age at menarche (year) & Multinomial & Multinomial \\ 
			& $\geq 14$ & 0.28 & 0.23 \\ 
			& $12-13$ & 0.55 & 0.59 \\ 
			& $<12$ & 0.17 & 0.18 \\ \midrule
			$X_3$ & \parbox{15em}{\raggedright Number of previous breast biopsies
				$(0/1/\geq2)$} & \parbox{8em}{\raggedright Poisson$(0.3)$} &
			\parbox{10em}{Poisson$(0.5)$} \\ \midrule
			$X_4$ & \parbox{15em}{\raggedright Number of first-degree relatives
				with breast cancer $(0/1/\geq2)$} & \parbox{8em}{\raggedright
				Poisson$(0.2)$} & \parbox{10em}{\raggedright Poisson$(0.2)$} \\
			\bottomrule
		\end{tabular}
	\end{center}
\end{table}

\subsection{Build Risk Prediction Model}
\label{sim1}
To implement CML, we generated a large independent dataset from the target population to fit the base model $\varphi(\vec{X})$. Using the quartiles of $\varphi(\vec{X})$, we defined four risk intervals, denoted as risk interval $r$ for $r = 1, 2, 3, 4$. Each individual in the target population was then assigned to risk group $r$ if their predicted risk, based on $\varphi(\vec{X})$, fell in risk interval $r$. Since $\varphi(\vec{X})$ was well-calibrated to the target population,  we estimated the average risk $p_r^e$ in each risk group directly by the observed incidence, that was the number of cases divided by the total number of individuals in the group. The tolerance for difference $d_r$ is set to $0.1$ in all risk groups. We then applied our proposed matching scheme to choose $n = 2000$ individuals from the source data and used CML on the matched sample to estimate regression coefficients in model~(\ref{sim_model}). For comparison purposes, we also applied CML and the standard maximum likelihood method to a random sample of size $n=2000$ from the source data. Each setting was repeated $1000$ times.

Table~\ref{estimation1} presents the estimation results for Scenario 1 and 2 with a medium effect size of the additional predictor $Z$, i.e., $\beta_{z^c}=0.5$. 
When source data represent a random sample from the target population (Table~\ref{estimation1}, Scenario 1), subsets chosen from the source data via PSM and random sampling (RS) produce consistent estimates using both the standard maximum likelihood method (ML) and CML, with CML producing smaller standard errors. 
Percent difference (\%Diff) is defined as the difference between the mean estimate and the true parameter value, expressed as a percentage of the true value (Table~\ref{estimation1}). Percent difference in Scenario 1 is all below $2\%$.
Results are consistent with $\beta_{z^c}=0.1$ and $0.9$, and are presented in the Supplement. 

\begin{table}[h]
	\begin{center}
		\caption{Estimation Results in Scenario 1 and 2 with Propensity Scores Estimated Using $\vec{X}$ only}
		\label{estimation1}
		\begin{tabular}{lrrlr|rlr|rlr}
			\toprule
			\textbf{Scenario 1}	&           & \multicolumn{6}{c|}{CML} & \multicolumn{3}{c}{ ML }  \\ \cline{3-8} \cline{9-11}
			&	        &  \multicolumn{3}{c}{PSM} & \multicolumn{3}{c|}{RS}  & \multicolumn{3}{c}{RS} \\ \midrule
			& True & Estimate & SE  & \%Diff  & Estimate & SE & \%Diff & Estimate & SE & \%Diff \\ \midrule
			$\beta_0$ & -3.02 & -3.039 & 0.187 & 0.6 & -3.049 & 0.198 & 1.0 & -3.051 & 0.210 & 1.0 \\ 
			$\beta_{x_1}$ & -0.50 & -0.508 & 0.074 & 1.6 & -0.503 & 0.075 & 0.6 & -0.505 & 0.092 & 0.9 \\ 
			$\beta_{x_2}$ & 0.40 & 0.399 & 0.115 & -0.2 & 0.407 & 0.114 & 1.7 & 0.408 & 0.118 & 1.9 \\ 
			$\beta_{x_3}$ & 0.30 & 0.299 & 0.125 & -0.3 & 0.299 & 0.130 & -0.4 & 0.299 & 0.138 & -0.2 \\ 
			$\beta_{x_4}$ & 0.65 & 0.643 & 0.125 & -1.0 & 0.648 & 0.126 & -0.3 & 0.648 & 0.143 & -0.2 \\ 
			$\beta_{z^c}$ & 0.50 & 0.503 & 0.058 & 0.6 & 0.502 & 0.057 & 0.4 & 0.502 & 0.057 & 0.4 \\   \midrule
			$\tau_0$ & -2.00 & -1.999 & 0.031 & <0.1 & -2.000 & 0.030 & -0.0 & -2.000 & 0.030 & <0.1 \\ 
			$\tau_1$ & 0.10 & 0.100 & 0.014 & <0.1 & 0.100 & 0.015 & 0.1 & 0.100 & 0.015 & 0.1 \\ 
			$\tau_2$ & -0.10 & -0.100 & 0.021 & -0.4 & -0.100 & 0.020 & 0.2 & -0.100 & 0.020 & 0.2 \\ 
			$\tau_3$ & 0.10 & 0.100 & 0.026 & 0.2 & 0.100 & 0.025 & -0.4 & 0.100 & 0.025 & -0.3 \\ 
			$\tau_4$ & 0.10 & 0.100 & 0.030 & -0.1 & 0.099 & 0.030 & -0.6 & 0.099 & 0.030 & -0.6 \\ 
			$\sigma$ & 0.60 & 0.599 & 0.009 & -0.2 & 0.599 & 0.009 & -0.1 & 0.599 & 0.009 & -0.1 \\   \midrule \midrule
			\textbf{Scenario 2}	&           & \multicolumn{6}{c|}{CML} & \multicolumn{3}{c}{ ML }  \\ \cline{3-8} \cline{9-11}
			&	        &  \multicolumn{3}{c}{PSM} & \multicolumn{3}{c|}{RS}  & \multicolumn{3}{c}{RS} \\ \midrule
			& True & Estimate & SE  & \%Diff  & Estimate & SE & \%Diff & Estimate & SE & \%Diff \\ \midrule
			$\beta_0$ & -3.02 & -2.888 & 0.136 & -4.4 & -3.304 & 0.181 & 9.4 & -2.330 & 0.223 & -22.8 \\ 
			$\beta_{x_1}$ & -0.50 & -0.502 & 0.044 & 0.4 & -0.343 & 0.066 & -31.4 & -0.498 & 0.087 & -0.4 \\ 
			$\beta_{x_2}$ & 0.40 & 0.402 & 0.086 & 0.6 & 0.509 & 0.099 & 27.2 & 0.403 & 0.112 & 0.8 \\ 
			$\beta_{x_3}$ & 0.30 & 0.317 & 0.099 & 5.5 & 0.535 & 0.085 & 78.4 & 0.299 & 0.095 & -0.3 \\ 
			$\beta_{x_4}$ & 0.65 & 0.688 & 0.072 & 5.8 & 0.717 & 0.103 & 10.3 & 0.652 & 0.126 & 0.3 \\ 
			$\beta_{z^c}$ & 0.50 & 0.502 & 0.049 & 0.4 & 0.500 & 0.047 & -0.0 & 0.503 & 0.047 & 0.6 \\    \midrule
			$\tau_0$ & -2.00 & -2.022 & 0.030 & 1.1 & -2.033 & 0.042 & 1.7 & -1.997 & 0.043 & -0.1 \\ 
			$\tau_1$ & 0.10 & 0.103 & 0.014 & 3.2 & 0.106 & 0.017 & 6.4 & 0.099 & 0.017 & -0.8 \\ 
			$\tau_2$ & -0.10 & -0.101 & 0.020 & 1.4 & -0.098 & 0.020 & -2.5 & -0.101 & 0.020 & 0.5 \\ 
			$\tau_3$ & 0.10 & 0.094 & 0.024 & -5.7 & 0.106 & 0.021 & 5.8 & 0.100 & 0.021 & 0.2 \\ 
			$\tau_4$ & 0.10 & 0.091 & 0.028 & -9.1 & 0.096 & 0.030 & -4.0 & 0.100 & 0.031 & 0.2 \\ 
			$\sigma$ & 0.60 & 0.590 & 0.009 & -1.7 & 0.591 & 0.009 & -1.5 & 0.599 & 0.010 & -0.2 \\   \bottomrule
		\end{tabular}
	\end{center}
\end{table}

When source data do not represent the target population, simply applying the standard maximum likelihood method fails to correct estimation bias in regression coefficients $\vec{\beta}$ (Scenario 2 and 3). The percent difference using ML reflects the actual difference in the regression coefficients of model~(\ref{sim_model}) between the target and source data.
For example, the mean estimate of the intercept $\beta_0$ under ML is close to the true value of $-2.32$ in the source data. While CML is able to correct estimation bias in $\beta_0$, the bias using PSM is all below $6\%$, but is as high as $78\%$ under CML alone without matching (Table~\ref{estimation1}, Scenario 2).
Our proposed PSM method substantially reduces estimation bias in prediction model coefficients in Scenario 3 where the source data dramatically deviate from the target population. Percent difference ranges from $1\%$ to $20\%$ under PSM, compared with from $1\%$ to $129\%$ when applying CML to a random sample from the source data (Table~\ref{estimation3}).
The conditional distribution of the new predictor $Z$ given $\vec{X}$, $f_{\vec{\tau}}(Z|\vec{X})$, is assumed to be the same in both target and source data. As a result, the estimates for $\vec{\tau}$ are consistent with the true values in all settings and their estimation results in scenario 3 are presented in the Supplement.

In section~\ref{sec:PSM}, we proposed to estimate the propensity score for each observation in the full sample using a logistic regression model of the indicator variable $R$ on the conventional predictors $\vec{X}$ only. To further evaluate the potential of the proposed matching approach, we conducted additional simulation studies assuming a random sample from the target population was available, allowing the propensity score to be estimated using both the outcome variable $Y$ and conventional predictors $\vec{X}$ through model
\begin{equation}
	\label{add.psm}
	\text{logit} P(R=1|\vec{X}, Y) = \alpha_0 +\vec{\alpha}^T_1 \vec{X} + \alpha_2Y.
\end{equation}
All other steps remained the same as described above. Estimation results of the prediction model coefficients were comparable between the two propensity score specifications in Scenarios 1 and 3, while in Scenario 2, using both $Y$ and $\vec{X}$ yielded slightly better results, with most \%Diff values within $3\%$. Full results are included in the Supplement.

\begin{table}[h]
	\begin{center}
\caption{Estimation Results in Scenario 3 with Propensity Scores Estimated Using $\vec{X}$ Only}
		\label{estimation3}
		\begin{tabular}{lrrlr|rlr|rlr}
			\toprule
			&           & \multicolumn{6}{c|}{CML} & \multicolumn{3}{c}{ ML }  \\ \cline{3-8} \cline{9-11}
			&	        &  \multicolumn{3}{c}{PSM} & \multicolumn{3}{c|}{RS}  & \multicolumn{3}{c}{RS} \\ \midrule
			& True & Estimate & SE  & \%Diff  & Estimate & SE & \%Diff & Estimate & SE & \%Diff \\ \midrule
			$\beta_0$ & -2.39 & -2.533 & 0.197 & 6.0 & -1.988 & 0.225 & -16.8 & -3.403 & 0.390 & 42.4 \\ 
			$\beta_{x_1}$ & -0.50 & -0.493 & 0.048 & -1.3 & -0.659 & 0.062 & 31.7 & -0.598 & 0.147 & 19.7 \\ 
			$\beta_{x_2}$ & 0.40 & 0.400 & 0.151 & 0.1 & 0.184 & 0.151 & -54.1 & 0.478 & 0.202 & 19.6 \\ 
			$\beta_{x_3}$ & 0.30 & 0.278 & 0.168 & -7.2 & -0.087 & 0.155 & -129.0 & 0.352 & 0.179 & 17.5 \\ 
			$\beta_{x_4}$ & 0.65 & 0.632 & 0.118 & -2.8 & 0.621 & 0.170 & -4.4 & 0.787 & 0.225 & 21.0 \\ 
			$\beta_{z^c}$ & 0.10 & 0.113 & 0.089 & 13.1 & 0.113 & 0.094 & 12.7 & 0.115 & 0.095 & 15.4 \\  \midrule
			$\beta_0$ & -3.02 & -3.355 & 0.210 & 11.1 & -2.779 & 0.228 & -8.0 & -4.145 & 0.415 & 37.3 \\ 
			$\beta_{x_1}$ & -0.50 & -0.536 & 0.061 & 7.3 & -0.751 & 0.098 & 50.1 & -0.610 & 0.154 & 21.9 \\ 
			$\beta_{x_2}$ & 0.40 & 0.449 & 0.136 & 12.3 & 0.261 & 0.139 & -34.8 & 0.482 & 0.186 & 20.6 \\ 
			$\beta_{x_3}$ & 0.30 & 0.264 & 0.163 & -12.2 & -0.050 & 0.135 & -116.7 & 0.350 & 0.171 & 16.7 \\ 
			$\beta_{x_4}$ & 0.65 & 0.613 & 0.105 & -5.7 & 0.590 & 0.140 & -9.2 & 0.774 & 0.210 & 19.1 \\ 
			$\beta_{z^c}$ & 0.50 & 0.595 & 0.071 & 19.0 & 0.592 & 0.068 & 18.4 & 0.604 & 0.069 & 20.8 \\   \midrule
			$\beta_0$ & -3.79 & -4.386 & 0.287 & 15.7 & -3.884 & 0.316 & 2.5 & -5.131 & 0.453 & 35.4 \\ 
			$\beta_{x_1}$ & -0.50 & -0.602 & 0.096 & 20.4 & -0.825 & 0.105 & 65.0 & -0.602 & 0.160 & 20.4 \\ 
			$\beta_{x_2}$ & 0.40 & 0.474 & 0.147 & 18.5 & 0.265 & 0.155 & -33.7 & 0.484 & 0.194 & 21.0 \\ 
			$\beta_{x_3}$ & 0.30 & 0.271 & 0.149 & -9.8 & 0.089 & 0.138 & -70.3 & 0.363 & 0.163 & 21.0 \\ 
			$\beta_{x_4}$ & 0.65 & 0.629 & 0.115 & -3.2 & 0.665 & 0.117 & 2.2 & 0.789 & 0.206 & 21.3 \\ 
			$\beta_{z^c}$ & 0.90 & 1.073 & 0.079 & 19.2 & 1.087 & 0.084 & 20.8 & 1.099 & 0.085 & 22.2 \\   \bottomrule
		\end{tabular}
	\end{center}
\end{table}

\subsection{Evaluate Prediction Accuracy}
\label{sim2}
Once we built the enriched risk prediction model using both the conventional predictors $\vec{X}$ and the new predictor $Z$ with the source data, we evaluated the improvement in prediction accuracy due to $Z$. More specifically, we assessed change in true positive rate (TPR), positive predictive value (PPV), and AUC. True positive rate is the probability that a case is correctly identified and positive predictive value is the probability that a predicted case is an actual case. The area under the ROC curve evaluates a model's ability to distinguish cases from controls. It represents the probability that a randomly selected case is assigned a higher predicted risk than a randomly selected control \citep{hanley1982}. Greater values of these evaluation metrics indicate higher prediction accuracy of a model.

To evaluate the improvement in prediction accuracy, we randomly chose a sample of size $2000$ from the target cohort. Using this random sample, we computed each evaluation metric for the base model $\varphi(\vec{X})$ and the three enriched models obtained in section~\ref{sim1}. To estimate the potential maximum value of each evaluation metric, we fit model~(\ref{sim_model}) to the entire target cohort, referred to as the full model, and calculate each metric using this full model in the target cohort. To calculate TPR and PPV, the classification threshold was determined using the full model to restrict the false positive rate (FPR), the probability that a control is incorrectly identified as a case, to $10\%$ in the target cohort. This approach follows common practice to control FPR when selecting the threshold for clinical considerations such as minimizing the harm from unnecessary treatments \citep{pepe2003}.

\begin{table}[htbp]
	\centering
	\caption{Risk Prediction Accuracy under Different Analytical Methods and Propensity Score Specifications}
	\label{tab:acc.yx}
	\begin{tabular}{llcccccc}
		\toprule
		$\beta_{Z^c}$ & Metric & Base & Full & PSM $(Y,\vec{X})$ & PSM $(\vec{X})$ & CML & ML \\
		\midrule
		
		0.1 & AUC & 0.668 & 0.671 & 0.668 & 0.665 & 0.649 & 0.664 \\
		& TPR & 0.257 & 0.262 & 0.258 & 0.204 & 0.223 & 0.058 \\
		& PPV & 0.220 & 0.223 & 0.218 & 0.230 & 0.207 & 0.317 \\
		& TNR & 0.900 & 0.900 & 0.898 & 0.925 & 0.904 & 0.985 \\
		\midrule
		
		0.5 & AUC & 0.651 & 0.727 & 0.725 & 0.724 & 0.715 & 0.723 \\
		& TPR & 0.187 & 0.361 & 0.353 & 0.318 & 0.338 & 0.176 \\
		& PPV & 0.235 & 0.286 & 0.285 & 0.304 & 0.279 & 0.416 \\
		& TNR & 0.933 & 0.900 & 0.901 & 0.919 & 0.903 & 0.971 \\
		\midrule
		
		0.9 & AUC & 0.626 & 0.812 & 0.810 & 0.809 & 0.806 & 0.809 \\
		& TPR & 0.169 & 0.528 & 0.490 & 0.474 & 0.486 & 0.374 \\
		& PPV & 0.214 & 0.369 & 0.398 & 0.411 & 0.389 & 0.506 \\
		& TNR & 0.931 & 0.900 & 0.918 & 0.925 & 0.915 & 0.959 \\
		\bottomrule
	\end{tabular}
\end{table}

Table~\ref{tab:acc.yx} presents risk prediction accuracy of the base model and five enriched models across different effect sizes of the additional predictor $Z$ (i.e., $\beta_{z^c}$) in scenario 3. The difference in prediction accuracy between an enriched model and the base model represents the improvement due to predictor $Z$. 
The full model represents the potential maximum prediction accuracy given a fixed FPR value of $10\%$ (Table~\ref{tab:acc.yx}, Full). 
PSM($Y,\vec{X}$) and PSM($\vec{X}$) represent the proposed matching approach with propensity scores estimated using $(Y,\vec{X})$ and $\vec{X}$ only, respectively. CML applies the constrained maximum likelihood method to a random sample from the source population, while ML applies standard maximum likelihood estimation to the random sample.
Among the methods compared, PSM based on both $Y$ and $\vec{X}$ consistently achieves TPR and AUC very close to those of the full model across all effect sizes, indicating the greatest accuracy improvement due to $Z$.
In contrast, CML generally yields slightly lower metric values, by $1\%-2\%$, compared with PSM($Y, \vec{X}$). 
Overall, the propensity score matching approach shows a modest but consistent advantage over CML.
Risk estimates under ML are generally low, resulting in substantially lower TPR and higher PPV estimates than other methods at the same classification threshold (Table~\ref{tab:acc.yx}, ML).

\begin{figure}[htbp]
	\centering
	\begin{subfigure}[t]{0.48\linewidth}
		\centering
		\includegraphics[width=\linewidth]{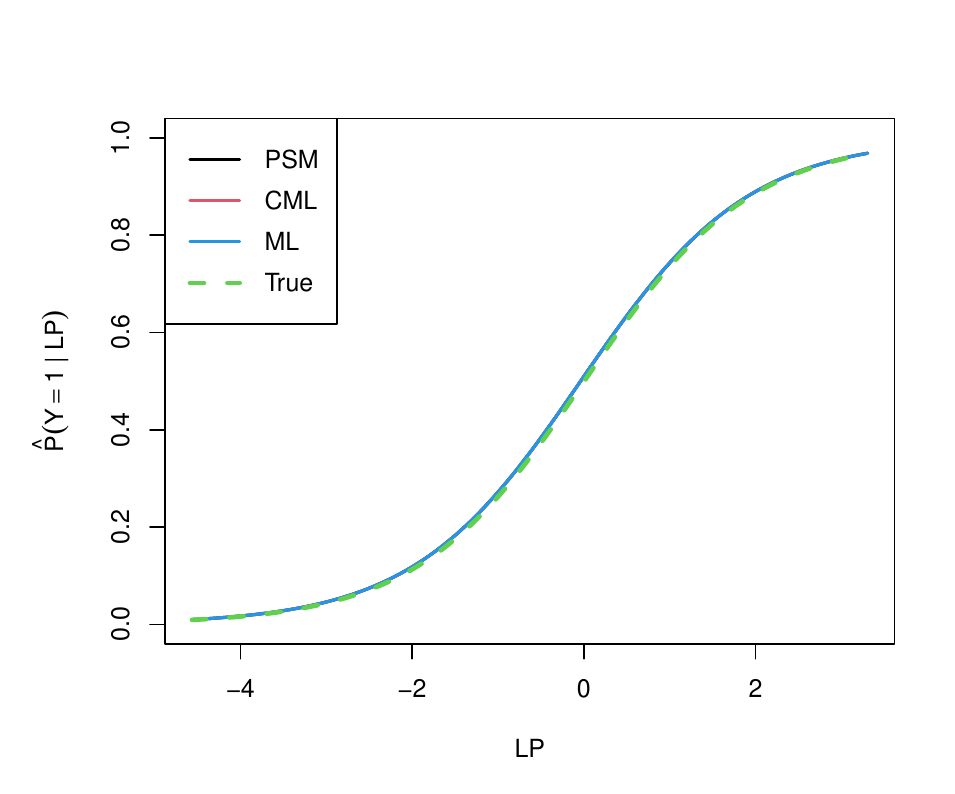}
		\caption{Scenario 1: Propensity score on $\vec{X}$}
		\label{fig:cb1a}
	\end{subfigure}
	\hfill
	\begin{subfigure}[t]{0.48\linewidth}
		\centering
		\includegraphics[width=\linewidth]{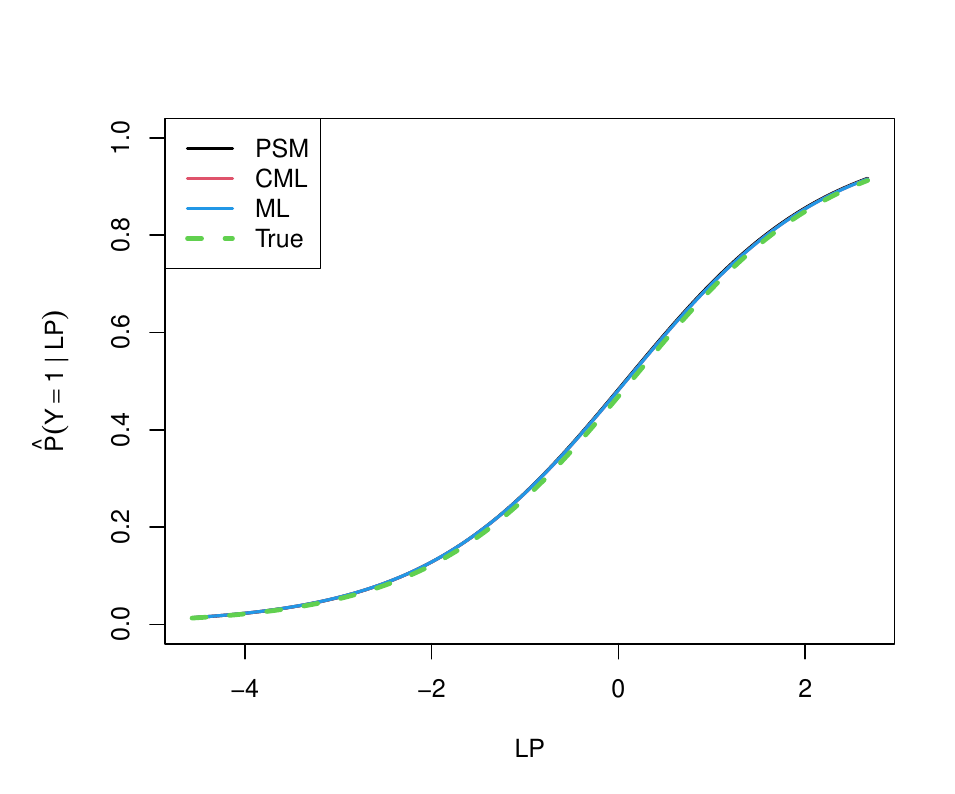}
		\caption{Scenario 1: Propensity score on $Y$ and $\vec{X}$}
		\label{fig:cb1b}
	\end{subfigure}
	
	\vspace{0.5cm}
	
	\begin{subfigure}[t]{0.48\linewidth}
		\centering
		\includegraphics[width=\linewidth]{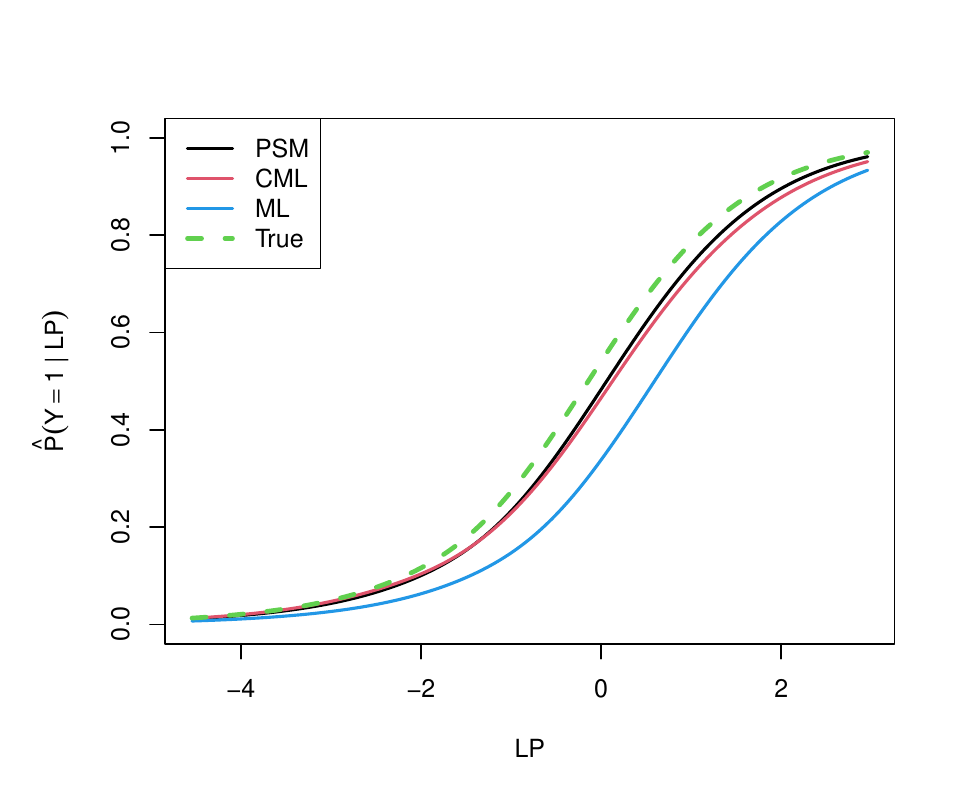}
		\caption{Scenario 2: Propensity score on $\vec{X}$}
		\label{fig:cb1c}
	\end{subfigure}
	\hfill
	\begin{subfigure}[t]{0.48\linewidth}
		\centering
		\includegraphics[width=\linewidth]{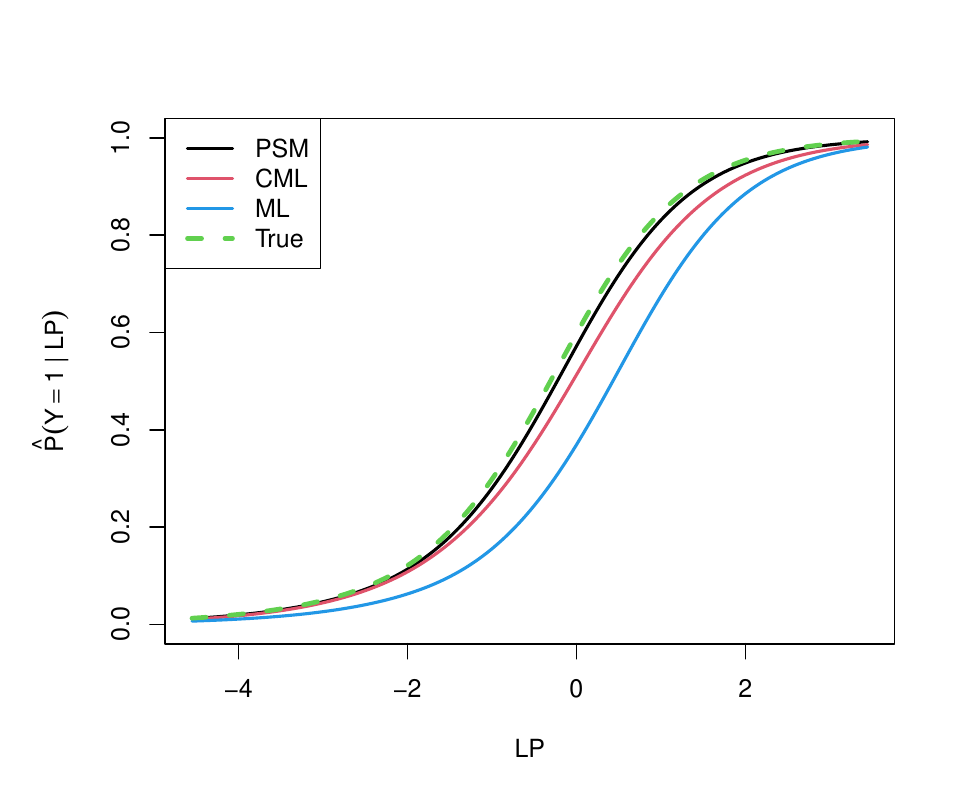}
		\caption{Scenario 2: Propensity score on $Y$ and $\vec{X}$}
		\label{fig:cb1d}
	\end{subfigure}
	
	\caption{Calibration curves of different risk prediction models in Scenario 1 and 2.}
	\label{fig:calibration}
\end{figure}

Because commonly used prediction accuracy metrics may not always be sensitive to differences in prediction performance (Cook, 2007 and Pencina et al., 2008), we further compared the enriched models using calibration curves. We randomly selected a sample of size $10000$ from the target population, and for each enriched model, we calculated the linear predictor (LP), $\hat \beta_0+\hat \beta_{x_1}X_1+\hat \beta_{x_2} X_2+\hat \beta_{x_3} X_3+\hat \beta_{x_4} X_4+\hat \beta_{z^c}Z^c$,
for each observation. We then fit a generalized additive model (GAM) with a logit link for the binary outcome $Y$ as a smooth function of the linear predictor. The calibration curve plotted the predicted risk given the linear predictor, $\hat P(Y=1|\text{LP})$, based on the fitted GAM against the linear predictor.
The same procedure was applied using the true model coefficients to obtain the true calibration curve for comparison.
Figure~\ref{fig:calibration} presents the calibration curves for Scenarios 1 and 2 with medium effect size of the additional predictor $Z$ (i.e., $\beta_z=0.5$). In Scenario 1, because the source data represent a random sample from the target population, all methods produce consistent coefficient estimates, and their calibration curves all overlap with the true calibration curve (Fig~\ref{fig:cb1a} and \ref{fig:cb1b}). In Scenario 2, the PSM calibration curve closely overlap with the true curve, whereas the CML and ML curves show greater deviations, indicating better prediction accuracy with PSM (Fig~\ref{fig:cb1c} and \ref{fig:cb1d}).

\begin{figure}[htbp]
	\centering
	\begin{subfigure}[t]{0.48\linewidth}
		\centering
		\includegraphics[width=\linewidth]{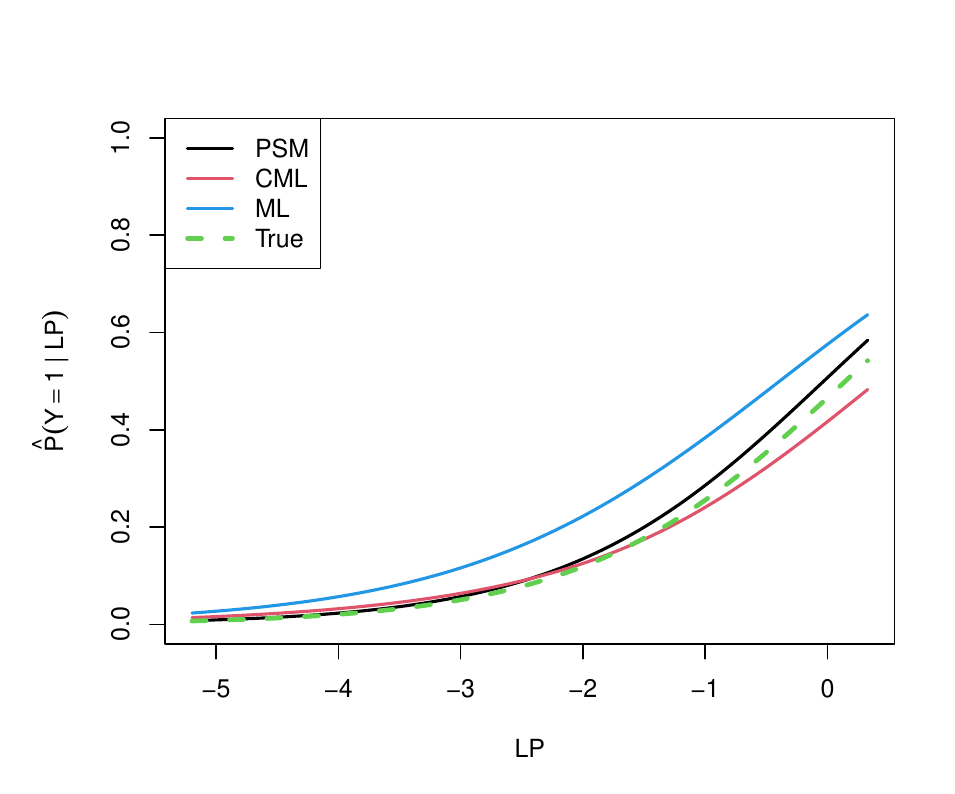}
		\caption{Propensity score on $\vec{X}$, $\beta_{Z^c}=0.1$}
		\label{fig:cb21X}
	\end{subfigure}
	\hfill
	\begin{subfigure}[t]{0.48\linewidth}
		\centering
		\includegraphics[width=\linewidth]{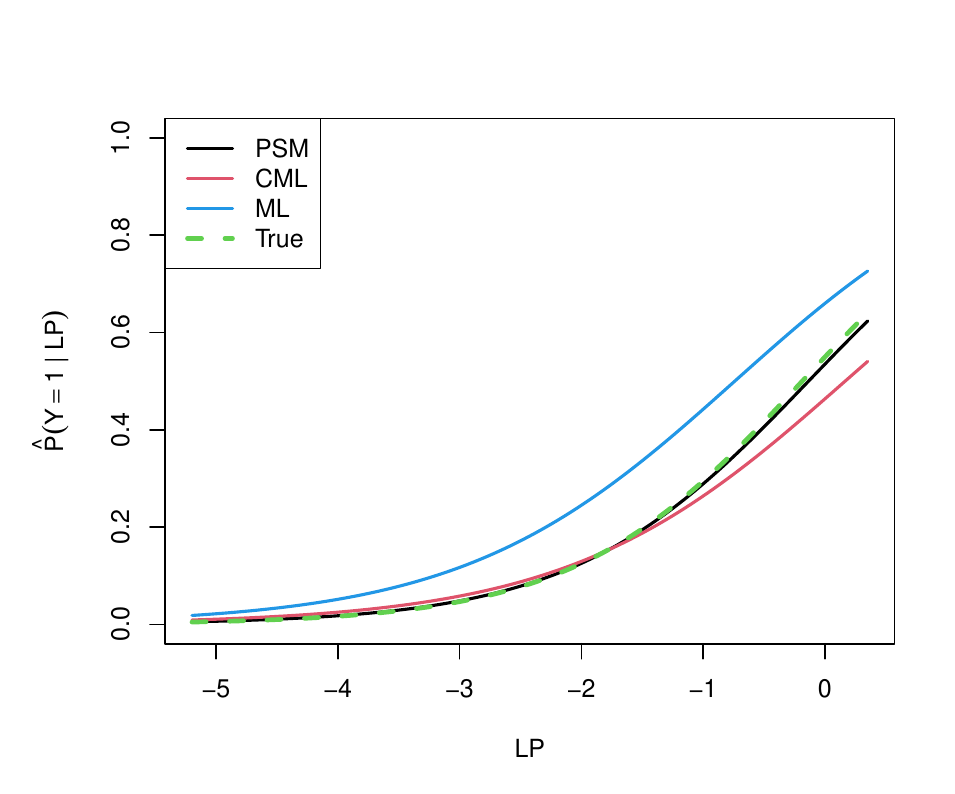}
		\caption{Propensity score on $Y$ and $\vec{X}$, $\beta_{Z^c}=0.1$}
		\label{fig:cb21YX}
	\end{subfigure}
	
	\vspace{0.4cm}
	
	\begin{subfigure}[t]{0.48\linewidth}
		\centering
		\includegraphics[width=\linewidth]{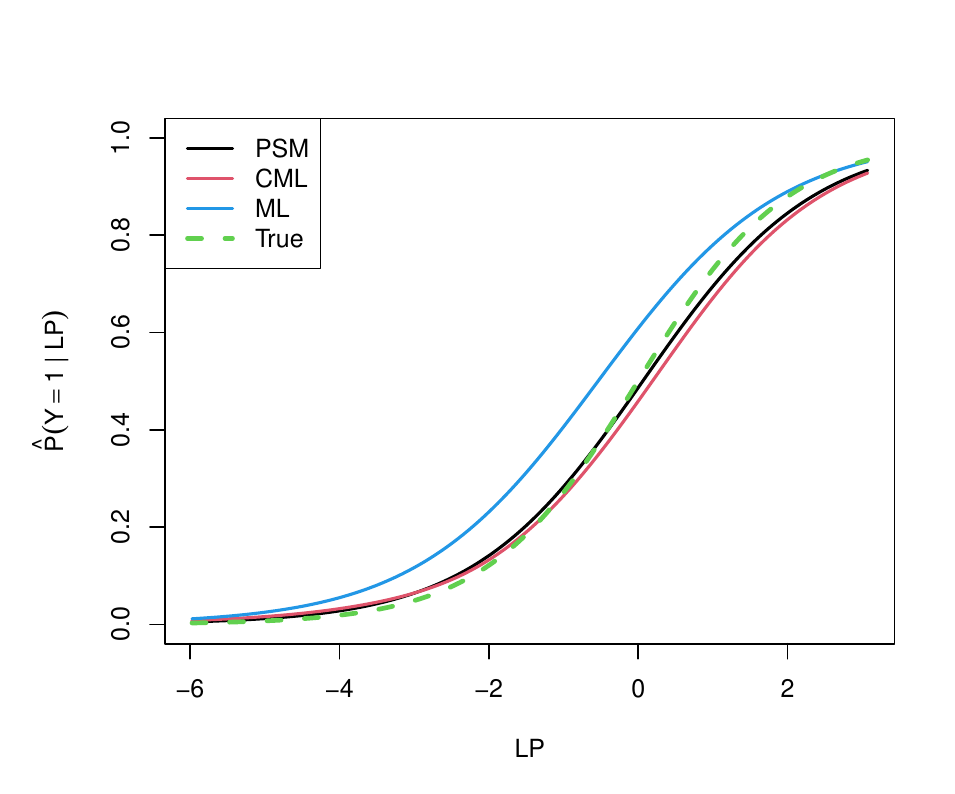}
		\caption{Propensity score on $\vec{X}$, $\beta_{Z^c}=0.5$}
		\label{fig:cb25X}
	\end{subfigure}
	\hfill
	\begin{subfigure}[t]{0.48\linewidth}
		\centering
		\includegraphics[width=\linewidth]{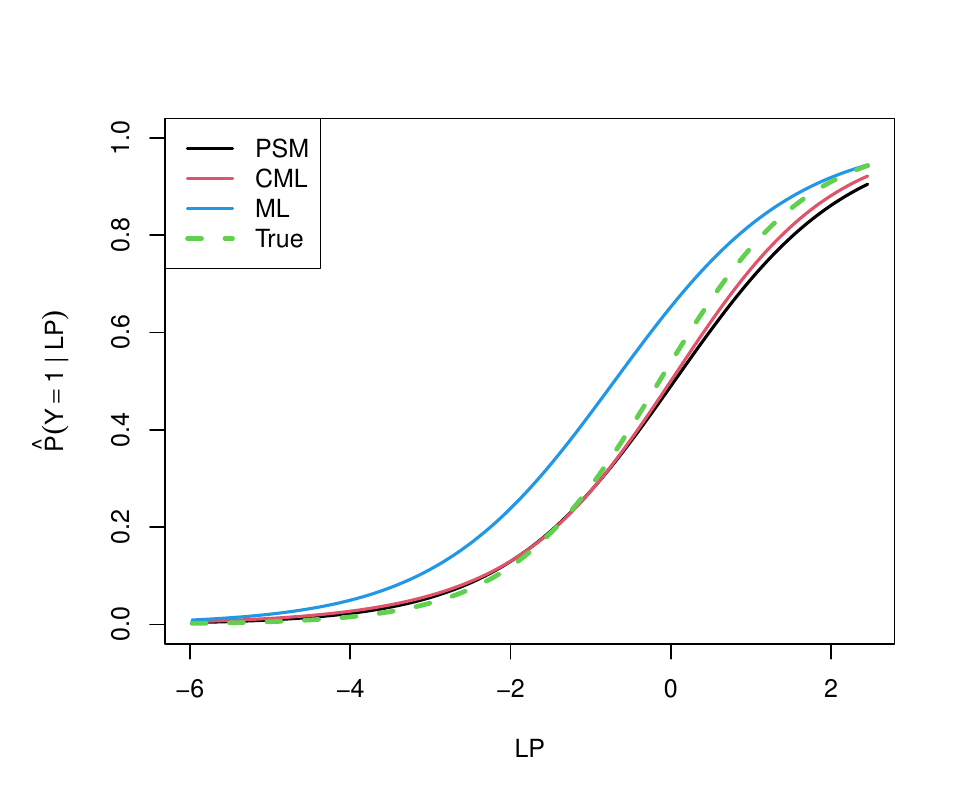}
		\caption{Propensity score on $Y$ and $\vec{X}$, $\beta_{Z^c}=0.5$}
		\label{fig:cb25YX}
	\end{subfigure}
	
	\vspace{0.4cm}
	
	\begin{subfigure}[t]{0.48\linewidth}
		\centering
		\includegraphics[width=\linewidth]{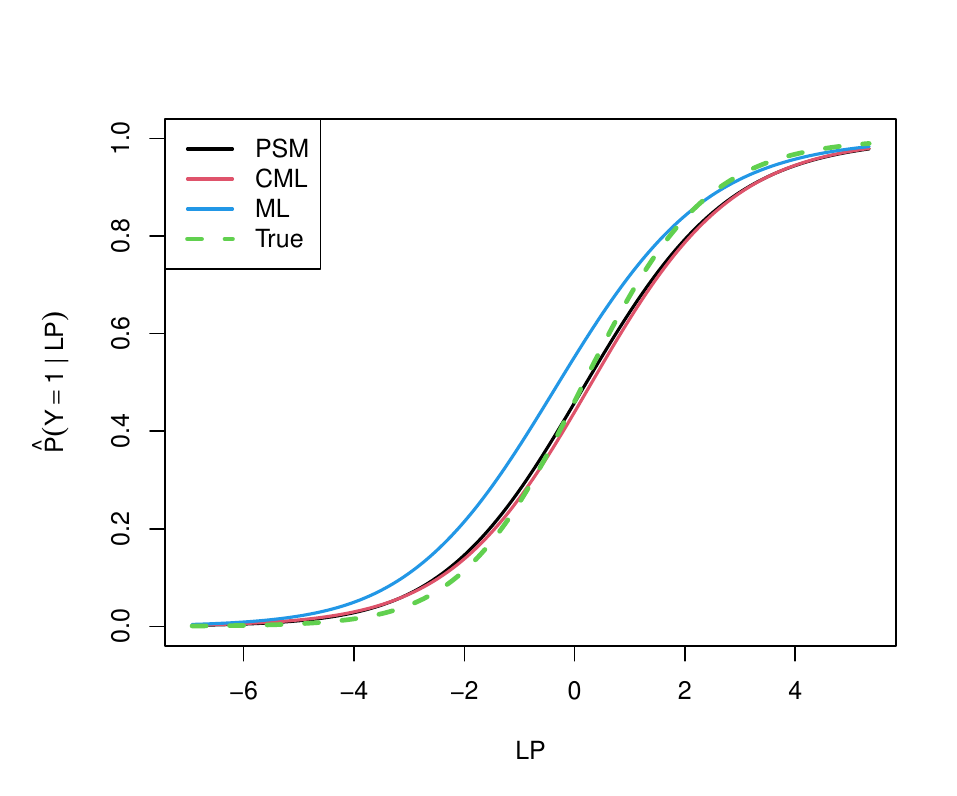}
		\caption{Propensity score on $\vec{X}$, $\beta_{Z^c}=0.9$}
		\label{fig:cb29X}
	\end{subfigure}
	\hfill
	\begin{subfigure}[t]{0.48\linewidth}
		\centering
		\includegraphics[width=\linewidth]{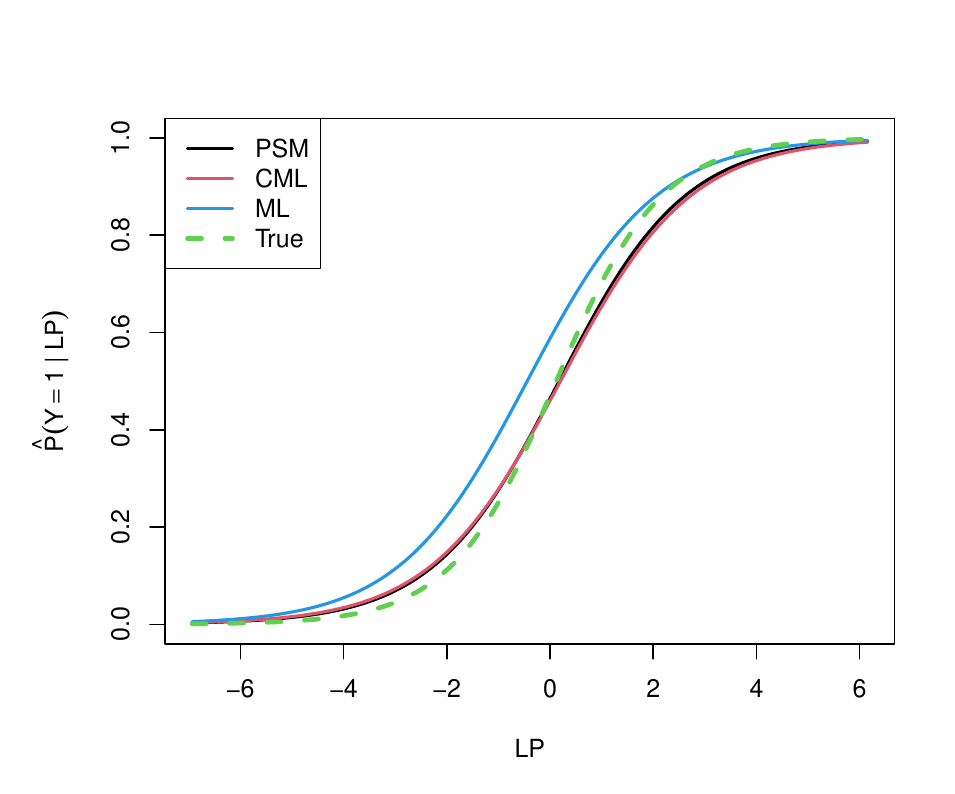}
		\caption{Propensity score on $Y$ and $\vec{X}$, $\beta_{Z^c}=0.9$}
		\label{fig:cb29YX}
	\end{subfigure}
	
	\caption{Calibration curves under different propensity score specifications
		and effect sizes of the additional predictor $Z$ in Scenario 3.}
	\label{fig:calibration_scenario3}
\end{figure}

Figure~\ref{fig:calibration_scenario3} presents calibration curves for scenario 3 across different effect sizes of the additional predictor $Z$. For the matching approach, propensity scores are either estimated using the conventional predictors $\vec{X}$ only (left panels) or both the outcome $Y$ and $\vec{X}$ (right panels). The PSM curves generally overlap closely with the true curve while the standard ML method does not account for sampling bias and shows the greatest deviation from the true curve. CML and PSM show comparable performance at the medium (Fig~\ref{fig:cb25X} and \ref{fig:cb25YX}) and high effect sizes (Fig~\ref{fig:cb29X} and \ref{fig:cb29YX}) of the additional predictor $Z$. PSM is slightly closer to the true curve at the low effect size of $Z$ (Fig~\ref{fig:cb21X} and \ref{fig:cb21YX}).

\section{Application to the Penn Mammography Cohort Data}
\label{real}
We then evaluated our new method using real-world breast cancer data from the Penn Mammography Cohort. This cohort included 16064 Caucasian women aged 40 to 85 years who underwent their first breast cancer screening mammogram at Penn Medicine between 2010 and 2014. Participants who developed invasive breast cancer within five years following a negative screening mammogram were classified as cases, comprising 1.46\% (n=234) of the cohort. 
The main purpose of our study was to develop an accurate risk prediction model for breast cancer that incorporates screening mammogram, measured by percent mammographic density ($Z$), in addition to the conventional predictors in BCRAT including age at first live birth ($X_1$), age at menarche ($X_2$), number of previous biopsies ($X_3$), and number of first-degree relatives who had breast cancer ($X_4$). 
Table~\ref{tab:marginal_dist} presents the distributions of conventional predictors in the Penn Mammography Cohort and the general U.S. female population based on the National Health Interview Survey (NHIS). The NHIS data were adopted from the work of \citet{cao2024}. Participants in the Penn Mammography Cohort tended to have an older age at first live birth and a younger age at menarche. They also tended to have a greater number of previous biopsies and a stronger family history of breast cancer, as reflected by a higher proportion having first-degree relatives with invasive breast cancer. These discrepancies suggest that the Penn Mammography Cohort may not represent the general population.

\begin{table}[htbp]
	\centering
	\caption{Estimated marginal distributions of predictors in the National Health Interview Survey (NHIS) and the Penn Mammography Cohort}
	\label{tab:marginal_dist}
	\begin{tabular}{llcc}
		\hline
		\textbf{Variable} & \textbf{Category} & \textbf{NHIS (\%)} & \textbf{Penn Biobank (\%)} \\
		\hline
		Age at first live birth ($X_1$)
		& $<20$  &19.8  & 22.0   \\
		& 20--24 & 35.6 & 22.2 \\
		& 25--29 or nulliparous & 34.0 & 37.9  \\
		& $\ge 30$ & 10.6 & 18.0  \\
		\hline
		Age at menarche ($X_2$)
		& $\ge 14$ & 28.3 & 25.6  \\
		& 12--13 & 55.1 & 52.8  \\
		& $<12$ & 16.6 & 21.5  \\
		\hline
		Number of previous biopsies ($X_3$)
		& 0 & 85.3 & 77.2  \\
		& 1 & 10.7 & 17.4  \\
		& $\ge 2$ & 4.0 & 5.5  \\
		\hline
		Number of affected first-degree relatives ($X_4$)
		& 0 & 88.2 & 83.7  \\
		& 1 & 10.8 & 14.5  \\
		& $\ge 2$ & 1.0 & 1.8  \\
		\hline
	\end{tabular}
\end{table}

We next fit risk prediction models using different methods to address the discrepancies and compared prediction accuracy. 
To implement CML, we followed the approach of \citet{cao2024}.
Because BCRAT estimates the absolute risk of developing invasive breast cancer for a given age period and has been widely validated in the general U.S. female population, we derived the base model $\varphi(\vec{X})$ from BCRAT, where $\vec{X}$ was defined as the vector of ($X_1, X_2, X_3, X_4$). 
First, we treated the distributions of the conventional predictors in $\vec{X}$ as fixed in the CML analysis. The additional predictor \(Z\) was categorized into ten intervals, \((0,0.1], (0.1,0.2], \ldots, (0.9,1]\), and the resulting discrete variable, denoted by \(Z^c\), was coded with integers from 0 to 9, respectively. The conditional distribution of the additional predictor $Z$ given conventional predictors $\vec{X}$ was assumed the same in the Penn Mammography Cohort and the general population, and was modeled by a log normal distribution $\text{log}Z \sim N(\mu, \sigma^2)$ with mean $\mu=\tau_0+\tau_1X_1+\tau_2X_2+\tau_3X_3+\tau_4X_4$, truncated to $(-\infty, 0)$.
Second, we estimated the absolute risk of invasive breast cancer given each value of $\vec{X}$ for each 5-year age period from 25 to 75 using the BCRA package in R.  Then we estimated the base model $\varphi(\vec{X})$ for each value of $\vec{X}$ by taking a weighted average of the absolute risks across all 5-year age intervals \citep{cao2024}. The weights were the proportions of the U.S. female population in each age interval, obtained from NHIS. We then used the quartiles of the base model to form four risk intervals for the CML  constraints and set the tolerance for difference in inequality~(\ref{constraints}) to 0.1. For comparison, the naive method ignored the discrepancies in predictor distributions between the Penn Mammography Cohort and the general population and applied the standard maximum likelihood estimation based on model~(\ref{sim_model}).

Because only summary-level information about the general population is available, to implement PSM, we first generated a pseudo-cohort of the same size as the Penn Mammography Cohort ($N_s=16064$) to represent the general population based on the distributions of the conventional predictors from NHIS, assuming that all variables are independent. 
Second, we combined the pseudo-cohort and the Penn Mammography Cohort to form the full sample, and created an indicator variable $R$ with $R=1$ indicating an individual from the pseudo cohort and $R=0$ from the Penn Biobank cohort. 
We then fit logistic regression model~(\ref{psm}) and estimated the propensity score $\widehat P(R=1|\vec{X})$ for each observation in the full sample. 
We next drew a random sample of size $2000$ from the pseudo-cohort and matched each observation to one from the Penn Mammography Cohort with the closest propensity score, resulting in a matched Penn Mammography Cohort sample with distributions of the conventional predictors similar to those in the general population.
Finally, we fit the risk prediction model by applying CML on the matched Penn Mammography Cohort sample. We bootstrapped the Penn Mammography Cohort 1000 times to obtain the mean estimates of the regression coefficients and the standard errors in the risk prediction models.

\begin{table}[htbp]
	\centering
	\caption{Parameter estimates in risk prediction models using the Penn Mammography Cohort data}
	\label{tab:real.est}
	\begin{tabular}{lccc}
		\hline
		& PSM & CML & Standard \\
		Parameter & Estimate (SE) & Estimate (SE) & Estimate (SE) \\
		\hline
		$\beta_0$       & -3.904 (0.425) & -3.620 (0.416) & -4.848 (0.562) \\
		$\beta_{x_1}$ (age at first live birth)   & -0.384 (0.112) & -0.481 (0.105) &  0.094 (0.207) \\
		$\beta_{x_2}$ (age at menarche)  &  0.306 (0.333) &  0.181 (0.320) &  0.093 (0.313) \\
		$\beta_{x_3}$ (number of previous biopsies) &  0.715 (0.240) &  0.463 (0.324) &  0.372 (0.311) \\
		$\beta_{x_4}$ (number of affected first-degree relatives)  &  0.672 (0.342) &  0.675 (0.340) &  0.478 (0.396) \\
		$\beta_{z^c}$ (percent mammographic density)   &  0.017 (0.133) &  0.055 (0.119) &  0.030 (0.160) \\
		\hline
		$\tau_0$        & -2.175 (0.030) & -2.160 (0.032) & -2.161 (0.032) \\
		$\tau_{x_1}$    &  0.110 (0.015) &  0.106 (0.013) &  0.106 (0.013) \\
		$\tau_{x_2}$    & -0.079 (0.020) & -0.078 (0.021) & -0.078 (0.020) \\
		$\tau_{x_3}$    &  0.052 (0.030) &  0.048 (0.027) &  0.048 (0.026) \\
		$\tau_{x_4}$    & -0.001 (0.037) &  0.006 (0.034) &  0.005 (0.033) \\
		$\sigma$        &  0.616 (0.010) &  0.623 (0.011) &  0.622 (0.010) \\
		\hline
	\end{tabular}
\end{table}

Table~\ref{tab:real.est} presents mean estimates of the regression coefficients and the bootstrap standard errors for the risk prediction models under different methods. Without accounting for discrepancies in predictor distributions between the Penn Mammography Cohort and the general population, the standard method can produce substantially different log odds ratio estimates compared with the other two methods. The standard method also yielded larger standard errors than the other two methods for most of the estimates, suggesting lower precision in the corresponding parameter estimates. The constrained maximum likelihood method is able to use additional information about the target population through constraints derived from the base model in maximum likelihood estimation. These informative constraints rule out parameter values that are inconsistent with the information about the general population, which may explain the greater statistical efficiency of CML in estimating the regression coefficients.

The propensity score matching approach produced log odds ratio estimates for age at menarche and number of previous biopsies with larger magnitudes compared with the other two methods. It also produced larger estimated effect of family history of breast cancer than the standard method.
Based on Wald tests, the coefficients for age at first live birth and family history were statistically significant under both PSM and CML approaches, whereas the coefficient for number of previous biopsies was statistically significant only under PSM. 
The coefficients for age at menarche and the additional predictor, percent mammographic density, were not statistically significant under any method. The estimated log odds coefficient for percent mammographic density is relatively small under all three methods. The differences in coefficient estimates across the three methods are consistent with our plasmode simulation findings, which suggest that failing to account for the discrepancy between the source and target populations may lead to biased coefficient estimates of the risk prediction models.

\section{Discussion}
\label{discussion}
When incorporating new predictors into a well-calibrated existing risk prediction model, the source data available for model development may not represent the target population of interest. To address sampling bias in the source data and the resulting bias in evaluating improvement in prediction accuracy due to the new predictors, a constrained maximum likelihood method has been developed \citep{cao2024}.
This CML method uses information about the target population via constraints derived from the existing base model while estimating the effects of the new predictors using the source data, which forces the enriched prediction model to preserve the calibration of the base model in the target population.
One remaining issue is that when the source data differ substantially from the target population, CML may not adequately correct the bias in the estimates of the prediction model coefficients. Our proposed sampling method takes advantage of the propensity score matching approach in observational studies and selects a subset from the source data that more closely resembles the target population, followed by CML analysis of the selected sample. Extensive simulation studies show that our proposed method effectively reduces estimation bias in prediction model coefficients and thus improves prediction accuracy of the enriched model. 
Although the improvements in prediction accuracy achieved by the proposed method are modest, small improvements could still be clinically meaningful. For example, in early-stage cancer screening, correctly identifying just a few more true cases can lead to earlier diagnosis and treatment, which often significantly improves patient outcomes and survival rates. At large-scale screening, even a small improvement may impact a substantial number of additional patients.
Therefore, the practical benefit of improved prediction should be considered not only by the magnitude of changes in prediction metrics but also in the context of the size of the population being screened and the clinical consequences of improved case detection.

Our proposed method uses the one-to-one nearest-neighbor propensity score matching where each observation in the target sample is matched with one observation from the source cohort with the closest estimated propensity score. Other matching schemes may further improve comparability of the matched source sample with the target population and are worth further investigation. 
For example, caliper matching could improve match quality by restricting the difference in propensity score between the matched observations to be below a prespecified threshold \citep{austin2011caliper}, while one-to-many matching could retain more observations from the source cohort and potentially increase estimation efficiency \citep{ming2000}. 
Matching with replacement could also be considered, which allows the same source observation to be matched to multiple target observations and potentially reduces discrepancy in propensity score between matched observations when suitable source match is scarce \citep{stuart2010}.
Further research could systematically compare these alternative matching schemes and evaluate their impact on predictor balance, estimation bias and efficiency, and prediction accuracy of the enriched model.

Similar to propensity score matching in observational studies, the proposed method involves a tradeoff between estimation bias and statistical efficiency \citep{stuart2010}. 
Matching improves similarity between the source and target populations but excludes unmatched source observations from fitting the final prediction model, therefore reducing the effective sample size and potentially increasing variance of the parameter estimates. In our setting, this loss of efficiency is exchanged for better bias correction arising from differences in predictor distributions and the underlying outcome-predictor relationship between the source and target populations \citep{debray2015,pfeiffer2022}. 
With large biomedical datasets such as biobanks and electronic health record databases becoming increasingly available \citep{beesley2020, sudlow2015, verma2022}, this loss of efficiency may be less of a concern, as the source sample may remain sufficiently large even after matching and is able to prioritize bias reduction when substantial population differences are present.

In the breast cancer study using the Penn Mammography Cohort, if a random sample from the target population were available, the propensity score could be estimated using both the conventional predictors and the binary outcome. This additional information may further improve the similarity between the matched source sample and the general population, and consequently reduce estimation bias in regression coefficients and improve prediction accuracy. We further explored this scenario in additional simulation studies (table~\ref{tab:acc.yx}, figure~\ref{fig:calibration} and \ref{fig:calibration_scenario3}, Supplement).
In practice, however, only summary-level information about the general U.S. female population was available. In order to implement propensity score matching, we generated the four conventional predictors independently according to their respective marginal distributions provided by the National Health Interview Survey. Because the correlations among these predictors are relatively weak, the joint distribution of the generated predictors is expected to reasonably approximate the actual joint distribution in the general population. Future work could explore alternative strategies to estimate the propensity score without requiring to generate individual-level data from the target population.

\begin{acks}[Acknowledgments]
This work was supported by National Institutes of Health grants R01CA236468 and R01HL138306 with Jinbo Chen as principal investigator, and American Cancer Society grants RSG-23-1038098-01-HOPS, PASD-22-1003156-01-PASD, and 131052-MRSG-17-144-01-CCE, with Anne Marie McCarthy as principal investigator.
\end{acks}

\bibliographystyle{imsart-nameyear} 
\bibliography{PSM_ref}

\newpage
\section*{Supplement}
In this supplement, we provide additional simulation results that are not presented in the main manuscript. Table 1 and 2 present estimation results for scenario 1 and 2 with an effect size of $0.1$ and $0.9$ for the additional predictor $Z$ and propensity score estimated using the conventional predictors $\vec{X}$ only. Table 3 - 5 present estimation results for the same scenarios with an effect size of $0.1$, $0.5$, and $0.9$, respectively, but the propensity score is estimated using both the outcome variable $Y$ and $\vec{X}$. Table 6 and 7 present the full estimation results for scenario 3 with propensity score estimated using $\vec{X}$ only, and both $Y$ and $\vec{X}$, respectively.

	\begin{table}[h]
		\begin{center}
			\caption{Estimation Results for Scenarios 1 and 2 with Propensity Scores Estimated Using $\vec{X}$ Only and an Effect Size of 0.1 for the Additional Predictor $Z^c$}
			\label{estimation1}
			\begin{tabular}{lrrlr|rlr|rlr}
				\toprule
				\textbf{Scenario 1}	&           & \multicolumn{6}{c|}{CML} & \multicolumn{3}{c}{ ML }  \\ \cline{3-8} \cline{9-11}
				&	        &  \multicolumn{3}{c}{PSM} & \multicolumn{3}{c|}{RS}  & \multicolumn{3}{c}{RS} \\ \midrule
				& True & Estimate & SE  & \%Diff  & Estimate & SE & \%Diff & Estimate & SE & \%Diff \\ \midrule
				$\beta_0$ & -2.39 & -2.407 & 0.189 & 0.7 & -2.408 & 0.184 & 0.8 & -2.411 & 0.197 & 0.9 \\ 
				$\beta_{x_1}$ & -0.50 & -0.499 & 0.069 & -0.1 & -0.498 & 0.064 & -0.4 & -0.499 & 0.090 & -0.2 \\ 
				$\beta_{x_2}$ & 0.40 & 0.403 & 0.114 & 0.7 & 0.406 & 0.113 & 1.5 & 0.406 & 0.118 & 1.5 \\ 
				$\beta_{x_3}$ & 0.30 & 0.302 & 0.129 & 0.5 & 0.294 & 0.133 & -2.0 & 0.294 & 0.138 & -2.1 \\ 
				$\beta_{x_4}$ & 0.65 & 0.654 & 0.133 & 0.6 & 0.647 & 0.131 & -0.4 & 0.646 & 0.148 & -0.6 \\ 
				$\beta_{z^c}$ & 0.10 & 0.100 & 0.061 & 0.3 & 0.099 & 0.063 & -0.6 & 0.099 & 0.063 & -0.6 \\    \midrule 
				$\tau_0$ & -2.00 & -2.000 & 0.033 & <0.1 & -1.999 & 0.032 & -0.1 & -1.999 & 0.032 & -0.1 \\   
				$\tau_1$ & 0.10 & 0.100 & 0.015 & 0.5 & 0.100 & 0.015 & -0.2 & 0.100 & 0.015 & -0.2 \\ 
				$\tau_2$ & -0.10 & -0.101 & 0.020 & 0.8 & -0.100 & 0.020 & -0.4 & -0.100 & 0.020 & -0.4 \\ 
				$\tau_3$ & 0.10 & 0.100 & 0.025 & -0.0 & 0.100 & 0.026 & -0.3 & 0.100 & 0.026 & -0.3 \\ 
				$\tau_4$ & 0.10 & 0.100 & 0.032 & -0.2 & 0.100 & 0.031 & -0.1 & 0.100 & 0.031 & -0.1 \\ 
				$\sigma^2$ & 0.60 & 0.599 & 0.010 & -0.1 & 0.599 & 0.010 & -0.2 & 0.599 & 0.010 & -0.2 \\ 
				\hline\\  \midrule \midrule
				\textbf{Scenario 2}	&           & \multicolumn{6}{c|}{CML} & \multicolumn{3}{c}{ ML }  \\ \cline{3-8} \cline{9-11}
				&	        &  \multicolumn{3}{c}{PSM} & \multicolumn{3}{c|}{RS}  & \multicolumn{3}{c}{RS} \\ \midrule
				& True & Estimate & SE  & \%Diff  & Estimate & SE & \%Diff & Estimate & SE & \%Diff \\ \midrule
				$\beta_0$ & -2.39 & -2.287 & 0.114 & -4.3 & -2.698 & 0.169 & 12.9 & -1.685 & 0.204 & -29.5 \\ 
				$\beta_{x_1}$ & -0.50 & -0.507 & 0.038 & 1.5 & -0.375 & 0.052 & -25.0 & -0.499 & 0.082 & -0.1 \\ 
				$\beta_{x_2}$ & 0.40 & 0.407 & 0.080 & 1.7 & 0.536 & 0.100 & 33.9 & 0.402 & 0.106 & 0.6 \\ 
				$\beta_{x_3}$ & 0.30 & 0.307 & 0.101 & 2.4 & 0.538 & 0.085 & 79.5 & 0.296 & 0.094 & -1.3 \\ 
				$\beta_{x_4}$ & 0.65 & 0.677 & 0.077 & 4.2 & 0.711 & 0.125 & 9.4 & 0.649 & 0.129 & -0.2 \\ 
				$\beta_{z^c}$ & 0.10 & 0.098 & 0.048 & -1.8 & 0.099 & 0.048 & -0.7 & 0.099 & 0.048 & -0.6 \\     \midrule 
				$\tau_0$ & -2.00 & -2.005 & 0.031 & 0.3 & -2.006 & 0.044 & 0.3 & -1.999 & 0.044 & <0.1 \\ 
				$\tau_1$ & 0.10 & 0.101 & 0.015 & 0.7 & 0.101 & 0.018 & 1.2 & 0.100 & 0.018 & -0.4 \\ 
				$\tau_2$ & -0.10 & -0.100 & 0.020 & -0.3 & -0.100 & 0.021 & -0.1 & -0.100 & 0.021 & 0.2 \\ 
				$\tau_3$ & 0.10 & 0.099 & 0.025 & -1.0 & 0.101 & 0.020 & 0.6 & 0.100 & 0.020 & -0.2 \\ 
				$\tau_4$ & 0.10 & 0.098 & 0.031 & -1.8 & 0.099 & 0.030 & -1.4 & 0.100 & 0.030 & -0.1 \\ 
				$\sigma^2$ & 0.60 & 0.598 & 0.010 & -0.3 & 0.597 & 0.010 & -0.4 & 0.599 & 0.010 & -0.2 \\   \bottomrule
			\end{tabular}
		\end{center}
	\end{table}

	\begin{table}[h]
		\begin{center}
			\caption{Estimation Results for Scenarios 1 and 2 with Propensity Scores Estimated Using $\vec{X}$ Only and an Effect Size of 0.9 for the Additional Predictor $Z^c$}
			\label{estimation1.YX}
			\begin{tabular}{lrrlr|rlr|rlr}
				\toprule
				\textbf{Scenario 1}	&           & \multicolumn{6}{c|}{CML} & \multicolumn{3}{c}{ ML }  \\ \cline{3-8} \cline{9-11}
				&	        &  \multicolumn{3}{c}{PSM} & \multicolumn{3}{c|}{RS}  & \multicolumn{3}{c}{RS} \\ \midrule
				& True & Estimate & SE  & \%Diff  & Estimate & SE & \%Diff & Estimate & SE & \%Diff \\ \midrule
				$\beta_0$ & -3.79 & -3.823 & 0.234 & 0.9 & -3.811 & 0.227 & 0.5 & -3.812 & 0.239 & 0.6 \\ 
				$\beta_{x_1}$ & -0.50 & -0.501 & 0.094 & 0.3 & -0.504 & 0.089 & 0.9 & -0.505 & 0.097 & 1.0 \\ 
				$\beta_{x_2}$ & 0.40 & 0.407 & 0.128 & 1.7 & 0.403 & 0.126 & 0.6 & 0.404 & 0.131 & 0.9 \\ 
				$\beta_{x_3}$ & 0.30 & 0.303 & 0.132 & 1.1 & 0.301 & 0.136 & 0.3 & 0.300 & 0.144 & 0.1 \\ 
				$\beta_{x_4}$ & 0.65 & 0.649 & 0.136 & -0.1 & 0.648 & 0.138 & -0.3 & 0.647 & 0.160 & -0.5 \\ 
				$\beta_{z^c}$ & 0.90 & 0.906 & 0.065 & 0.7 & 0.906 & 0.065 & 0.7 & 0.906 & 0.065 & 0.7 \\    \midrule  
				$\tau_0$ & -2.00 & -2.000 & 0.031 & <0.1 & -2.000 & 0.032 & <0.1 & -2.000 & 0.032 & <0.1 \\ 
				$\tau_1$ & 0.10 & 0.099 & 0.015 & -0.5 & 0.100 & 0.015 & <0.1 & 0.100 & 0.015 & <0.1 \\ 
				$\tau_2$ & -0.10 & -0.099 & 0.020 & -1.0 & -0.100 & 0.020 & 0.4 & -0.100 & 0.020 & 0.4 \\ 
				$\tau_3$ & 0.10 & 0.101 & 0.026 & 0.9 & 0.100 & 0.025 & 0.5 & 0.100 & 0.025 & 0.4 \\ 
				$\tau_4$ & 0.10 & 0.099 & 0.031 & -0.7 & 0.100 & 0.029 & 0.4 & 0.100 & 0.030 & 0.3 \\ 
				$\sigma^2$ & 0.60 & 0.599 & 0.010 & -0.2 & 0.599 & 0.009 & -0.1 & 0.599 & 0.010 & -0.1 \\  \midrule    \midrule  
				\textbf{Scenario 2}	&           & \multicolumn{6}{c|}{CML} & \multicolumn{3}{c}{ ML }  \\ \cline{3-8} \cline{9-11}
				&	        &  \multicolumn{3}{c}{PSM} & \multicolumn{3}{c|}{RS}  & \multicolumn{3}{c}{RS} \\    \midrule
				& True & Estimate & SE  & \%Diff  & Estimate & SE & \%Diff & Estimate & SE & \%Diff \\ \midrule
				$\beta_0$ & -3.79 & -3.598 & 0.167 & -5.1 & -4.005 & 0.189 & 5.7 & -3.114 & 0.242 & -17.8 \\ 
				$\beta_{x_1}$ & -0.50 & -0.491 & 0.065 & -1.8 & -0.313 & 0.066 & -37.4 & -0.499 & 0.093 & -0.2 \\ 
				$\beta_{x_2}$ & 0.40 & 0.394 & 0.091 & -1.5 & 0.520 & 0.098 & 29.9 & 0.405 & 0.116 & 1.3 \\ 
				$\beta_{x_3}$ & 0.30 & 0.318 & 0.103 & 5.9 & 0.482 & 0.089 & 60.7 & 0.303 & 0.103 & 0.9 \\ 
				$\beta_{x_4}$ & 0.65 & 0.697 & 0.079 & 7.3 & 0.674 & 0.084 & 3.6 & 0.651 & 0.145 & 0.1 \\ 
				$\beta_{z^c}$ & 0.90 & 0.907 & 0.062 & 0.7 & 0.901 & 0.056 & 0.1 & 0.906 & 0.057 & 0.7 \\    \midrule  
				$\tau_0$ & -2.00 & -2.030 & 0.031 & 1.5 & -2.058 & 0.042 & 2.9 & -2.001 & 0.044 & <0.1 \\ 
				$\tau_1$ & 0.10 & 0.103 & 0.014 & 2.9 & 0.112 & 0.017 & 12.3 & 0.100 & 0.018 & -0.1 \\ 
				$\tau_2$ & -0.10 & -0.101 & 0.019 & 1.4 & -0.092 & 0.020 & -8.2 & -0.100 & 0.021 & -0.2 \\ 
				$\tau_3$ & 0.10 & 0.092 & 0.023 & -7.7 & 0.109 & 0.020 & 9.1 & 0.101 & 0.021 & 0.6 \\ 
				$\tau_4$ & 0.10 & 0.089 & 0.028 & -10.7 & 0.093 & 0.029 & -6.5 & 0.100 & 0.031 & -0.1 \\ 
				$\sigma^2$ & 0.60 & 0.584 & 0.009 & -2.7 & 0.587 & 0.009 & -2.1 & 0.599 & 0.010 & -0.2 \\ \bottomrule
			\end{tabular}
		\end{center}
	\end{table}

	\begin{table}[h]
		\begin{center}
			\caption{Estimation Results for Scenarios 1 and 2 with Propensity Scores Estimated Using Both $Y$ and $\vec{X}$ and an Effect Size of 0.1 for the Additional Predictor $Z^c$}
			\label{estimation1}
			\begin{tabular}{lrrlr|rlr|rlr}
				\toprule
				\textbf{Scenario 1}	&           & \multicolumn{6}{c|}{CML} & \multicolumn{3}{c}{ ML }  \\ \cline{3-8} \cline{9-11}
				&	        &  \multicolumn{3}{c}{PSM} & \multicolumn{3}{c|}{RS}  & \multicolumn{3}{c}{RS} \\ \midrule
				& True & Estimate & SE  & \%Diff  & Estimate & SE & \%Diff & Estimate & SE & \%Diff \\ \midrule
				$\beta_0$ & -2.39 & -2.388 & 0.175 & -0.1 & -2.408 & 0.184 & 0.8 & -2.411 & 0.197 & 0.9 \\ 
				$\beta_{x_1}$ & -0.50 & -0.504 & 0.065 & 0.8 & -0.498 & 0.064 & -0.4 & -0.499 & 0.090 & -0.2 \\ 
				$\beta_{x_2}$ & 0.40 & 0.400 & 0.111 & 0.1 & 0.406 & 0.113 & 1.5 & 0.406 & 0.118 & 1.5 \\ 
				$\beta_{x_3}$ & 0.30 & 0.290 & 0.131 & -3.4 & 0.294 & 0.133 & -2.0 & 0.294 & 0.138 & -2.1 \\ 
				$\beta_{x_4}$ & 0.65 & 0.641 & 0.133 & -1.4 & 0.647 & 0.131 & -0.4 & 0.646 & 0.148 & -0.6 \\ 
				$\beta_{z^c}$ & 0.10 & 0.100 & 0.060 & -0.5 & 0.099 & 0.063 & -0.6 & 0.099 & 0.063 & -0.6 \\    \midrule 
				$\tau_0$ & -2.00 & -2.000 & 0.033 & -0.0 & -1.999 & 0.032 & -0.1 & -1.999 & 0.032 & -0.1 \\ 
				$\tau_1$ & 0.10 & 0.100 & 0.015 & 0.3 & 0.100 & 0.015 & -0.2 & 0.100 & 0.015 & -0.2 \\ 
				$\tau_2$ & -0.10 & -0.101 & 0.020 & 0.7 & -0.100 & 0.020 & -0.4 & -0.100 & 0.020 & -0.4 \\ 
				$\tau_3$ & 0.10 & 0.100 & 0.025 & -0.3 & 0.100 & 0.026 & -0.3 & 0.100 & 0.026 & -0.3 \\ 
				$\tau_4$ & 0.10 & 0.100 & 0.031 & -0.3 & 0.100 & 0.031 & -0.1 & 0.100 & 0.031 & -0.1 \\ 
				$\sigma^2$ & 0.60 & 0.599 & 0.009 & -0.1 & 0.599 & 0.010 & -0.2 & 0.599 & 0.010 & -0.2 \\ 
				\hline\\  \midrule \midrule
				\textbf{Scenario 2}	&           & \multicolumn{6}{c|}{CML} & \multicolumn{3}{c}{ ML }  \\ \cline{3-8} \cline{9-11}
				&	        &  \multicolumn{3}{c}{PSM} & \multicolumn{3}{c|}{RS}  & \multicolumn{3}{c}{RS} \\ \midrule
				& True & Estimate & SE  & \%Diff  & Estimate & SE & \%Diff & Estimate & SE & \%Diff \\ \midrule
				$\beta_0$ & -2.39 & -2.388 & 0.178 & -0.1 & -2.698 & 0.169 & 12.9 & -1.685 & 0.204 & -29.5 \\ 
				$\beta_{x_1}$ & -0.50 & -0.503 & 0.065 & 0.5 & -0.375 & 0.052 & -25.0 & -0.499 & 0.082 & -0.1 \\ 
				$\beta_{x_2}$ & 0.40 & 0.408 & 0.113 & 1.9 & 0.536 & 0.100 & 33.9 & 0.402 & 0.106 & 0.6 \\ 
				$\beta_{x_3}$ & 0.30 & 0.303 & 0.127 & 1.0 & 0.538 & 0.085 & 79.5 & 0.296 & 0.094 & -1.3 \\ 
				$\beta_{x_4}$ & 0.65 & 0.652 & 0.133 & 0.2 & 0.711 & 0.125 & 9.4 & 0.649 & 0.129 & -0.2 \\ 
				$\beta_{z^c}$ & 0.10 & 0.098 & 0.062 & -2.4 & 0.099 & 0.048 & -0.7 & 0.099 & 0.048 & -0.6 \\     \midrule 
				$\tau_0$ & -2.00 & -2.006 & 0.031 & 0.3 & -2.006 & 0.044 & 0.3 & -1.999 & 0.044 & -0.0 \\ 
				$\tau_1$ & 0.10 & 0.101 & 0.015 & 0.8 & 0.101 & 0.018 & 1.2 & 0.100 & 0.018 & -0.4 \\ 
				$\tau_2$ & -0.10 & -0.100 & 0.020 & -0.1 & -0.100 & 0.021 & -0.1 & -0.100 & 0.021 & 0.2 \\ 
				$\tau_3$ & 0.10 & 0.098 & 0.025 & -1.5 & 0.101 & 0.020 & 0.6 & 0.100 & 0.020 & -0.2 \\ 
				$\tau_4$ & 0.10 & 0.097 & 0.031 & -2.6 & 0.099 & 0.030 & -1.4 & 0.100 & 0.030 & -0.1 \\ 
				$\sigma^2$ & 0.60 & 0.598 & 0.009 & -0.3 & 0.597 & 0.010 & -0.4 & 0.599 & 0.010 & -0.2 \\   \bottomrule
			\end{tabular}
		\end{center}
	\end{table}

	\begin{table}[h]
		\begin{center}
			\caption{Estimation Results for Scenarios 1 and 2 with Propensity Scores Estimated Using Both $Y$ and $\vec{X}$ and an Effect Size of 0.5 for the Additional Predictor $Z^c$}
			\label{estimation1.YX}
			\begin{tabular}{lrrlr|rlr|rlr}
				\toprule
				\textbf{Scenario 1}	&           & \multicolumn{6}{c|}{CML} & \multicolumn{3}{c}{ ML }  \\ \cline{3-8} \cline{9-11}
				&	        &  \multicolumn{3}{c}{PSM} & \multicolumn{3}{c|}{RS}  & \multicolumn{3}{c}{RS} \\ \midrule
				& True & Estimate & SE  & \%Diff  & Estimate & SE & \%Diff & Estimate & SE & \%Diff \\ \midrule
				$\beta_0$ & -3.02 & -3.034 & 0.201 & 0.5 & -3.049 & 0.198 & 1.0 & -3.051 & 0.210 & 1.0 \\ 
				$\beta_{x_1}$ & -0.50 & -0.509 & 0.075 & 1.8 & -0.503 & 0.075 & 0.6 & -0.505 & 0.092 & 0.9 \\ 
				$\beta_{x_2}$ & 0.40 & 0.404 & 0.115 & 1.0 & 0.407 & 0.114 & 1.7 & 0.408 & 0.118 & 1.9 \\ 
				$\beta_{x_3}$ & 0.30 & 0.298 & 0.131 & -0.7 & 0.299 & 0.130 & -0.4 & 0.299 & 0.138 & -0.2 \\ 
				$\beta_{x_4}$ & 0.65 & 0.640 & 0.125 & -1.6 & 0.648 & 0.126 & -0.3 & 0.648 & 0.143 & -0.2 \\ 
				$\beta_{z^c}$ & 0.50 & 0.500 & 0.058 & -0.0 & 0.502 & 0.057 & 0.4 & 0.502 & 0.057 & 0.4 \\    \midrule  
				$\tau_0$ & -2.00 & -2.000 & 0.031 & -0.0 & -2.000 & 0.030 & -0.0 & -2.000 & 0.030 & -0.0 \\ 
				$\tau_1$ & 0.10 & 0.100 & 0.015 & -0.1 & 0.100 & 0.015 & 0.1 & 0.100 & 0.015 & 0.1 \\ 
				$\tau_2$ & -0.10 & -0.099 & 0.021 & -0.8 & -0.100 & 0.020 & 0.2 & -0.100 & 0.020 & 0.2 \\ 
				$\tau_3$ & 0.10 & 0.100 & 0.026 & -0.2 & 0.100 & 0.025 & -0.4 & 0.100 & 0.025 & -0.3 \\ 
				$\tau_4$ & 0.10 & 0.099 & 0.029 & -1.0 & 0.099 & 0.030 & -0.6 & 0.099 & 0.030 & -0.6 \\ 
				$\sigma^2$ & 0.60 & 0.599 & 0.009 & -0.2 & 0.599 & 0.009 & -0.1 & 0.599 & 0.009 & -0.1 \\   \midrule    \midrule  
				\textbf{Scenario 2}	&           & \multicolumn{6}{c|}{CML} & \multicolumn{3}{c}{ ML }  \\ \cline{3-8} \cline{9-11}
				&	        &  \multicolumn{3}{c}{PSM} & \multicolumn{3}{c|}{RS}  & \multicolumn{3}{c}{RS} \\    \midrule
				& True & Estimate & SE  & \%Diff  & Estimate & SE & \%Diff & Estimate & SE & \%Diff \\ \midrule
				$\beta_0$ & -3.02 & -2.992 & 0.201 & -0.9 & -3.304 & 0.181 & 9.4 & -2.330 & 0.223 & -22.8 \\ 
				$\beta_{x_1}$ & -0.50 & -0.500 & 0.077 & -0.1 & -0.343 & 0.066 & -31.4 & -0.498 & 0.087 & -0.4 \\ 
				$\beta_{x_2}$ & 0.40 & 0.405 & 0.118 & 1.1 & 0.509 & 0.099 & 27.2 & 0.403 & 0.112 & 0.8 \\ 
				$\beta_{x_3}$ & 0.30 & 0.301 & 0.133 & 0.3 & 0.535 & 0.085 & 78.4 & 0.299 & 0.095 & -0.3 \\ 
				$\beta_{x_4}$ & 0.65 & 0.660 & 0.137 & 1.5 & 0.717 & 0.103 & 10.3 & 0.652 & 0.126 & 0.3 \\ 
				$\beta_{z^c}$ & 0.50 & 0.502 & 0.057 & 0.5 & 0.500 & 0.047 & -0.0 & 0.503 & 0.047 & 0.6 \\     \midrule  
				$\tau_0$ & -2.00 & -2.024 & 0.030 & 1.2 & -2.033 & 0.042 & 1.7 & -1.997 & 0.043 & -0.1 \\ 
				$\tau_1$ & 0.10 & 0.104 & 0.014 & 3.9 & 0.106 & 0.017 & 6.4 & 0.099 & 0.017 & -0.8 \\ 
				$\tau_2$ & -0.10 & -0.101 & 0.020 & 1.4 & -0.098 & 0.020 & -2.5 & -0.101 & 0.020 & 0.5 \\ 
				$\tau_3$ & 0.10 & 0.093 & 0.024 & -7.5 & 0.106 & 0.021 & 5.8 & 0.100 & 0.021 & 0.2 \\ 
				$\tau_4$ & 0.10 & 0.087 & 0.030 & -12.7 & 0.096 & 0.030 & -4.0 & 0.100 & 0.031 & 0.2 \\ 
				$\sigma^2$ & 0.60 & 0.588 & 0.009 & -1.9 & 0.591 & 0.009 & -1.5 & 0.599 & 0.010 & -0.2 \\   \bottomrule
			\end{tabular}
		\end{center}
	\end{table}

	\begin{table}[h]
		\begin{center}
			\caption{Estimation Results for Scenarios 1 and 2 with Propensity Scores Estimated Using Both $Y$ and $\vec{X}$ and an Effect Size of 0.9 for the Additional Predictor $Z^c$}
			\label{estimation1.YX}
			\begin{tabular}{lrrlr|rlr|rlr}
				\toprule
				\textbf{Scenario 1}	&           & \multicolumn{6}{c|}{CML} & \multicolumn{3}{c}{ ML }  \\ \cline{3-8} \cline{9-11}
				&	        &  \multicolumn{3}{c}{PSM} & \multicolumn{3}{c|}{RS}  & \multicolumn{3}{c}{RS} \\ \midrule
				& True & Estimate & SE  & \%Diff  & Estimate & SE & \%Diff & Estimate & SE & \%Diff \\ \midrule
				$\beta_0$ & -3.79 & -3.816 & 0.232 & 0.7 & -3.811 & 0.227 & 0.5 & -3.812 & 0.239 & 0.6 \\ 
				$\beta_{x_1}$ & -0.50 & -0.501 & 0.089 & 0.2 & -0.504 & 0.089 & 0.9 & -0.505 & 0.097 & 1.0 \\ 
				$\beta_{x_2}$ & 0.40 & 0.407 & 0.127 & 1.8 & 0.403 & 0.126 & 0.6 & 0.404 & 0.131 & 0.9 \\ 
				$\beta_{x_3}$ & 0.30 & 0.288 & 0.133 & -3.9 & 0.301 & 0.136 & 0.3 & 0.300 & 0.144 & 0.1 \\ 
				$\beta_{x_4}$ & 0.65 & 0.645 & 0.134 & -0.8 & 0.648 & 0.138 & -0.3 & 0.647 & 0.160 & -0.5 \\ 
				$\beta_{z^c}$ & 0.90 & 0.908 & 0.066 & 0.9 & 0.906 & 0.065 & 0.7 & 0.906 & 0.065 & 0.7 \\      \midrule  
				$\tau_0$ & -2.00 & -2.000 & 0.031 & -0.0 & -2.000 & 0.032 & -0.0 & -2.000 & 0.032 & -0.0 \\ 
				$\tau_1$ & 0.10 & 0.100 & 0.015 & -0.3 & 0.100 & 0.015 & 0.0 & 0.100 & 0.015 & 0.0 \\ 
				$\tau_2$ & -0.10 & -0.099 & 0.021 & -0.6 & -0.100 & 0.020 & 0.4 & -0.100 & 0.020 & 0.4 \\ 
				$\tau_3$ & 0.10 & 0.100 & 0.026 & 0.0 & 0.100 & 0.025 & 0.5 & 0.100 & 0.025 & 0.4 \\ 
				$\tau_4$ & 0.10 & 0.099 & 0.030 & -1.0 & 0.100 & 0.029 & 0.4 & 0.100 & 0.030 & 0.3 \\ 
				$\sigma^2$ & 0.60 & 0.599 & 0.010 & -0.2 & 0.599 & 0.009 & -0.1 & 0.599 & 0.010 & -0.1 \\   \midrule    \midrule  
				\textbf{Scenario 2}	&           & \multicolumn{6}{c|}{CML} & \multicolumn{3}{c}{ ML }  \\ \cline{3-8} \cline{9-11}
				&	        &  \multicolumn{3}{c}{PSM} & \multicolumn{3}{c|}{RS}  & \multicolumn{3}{c}{RS} \\    \midrule
				& True & Estimate & SE  & \%Diff  & Estimate & SE & \%Diff & Estimate & SE & \%Diff \\ \midrule
				$\beta_0$ & -3.79 & -3.694 & 0.217 & -2.5 & -4.005 & 0.189 & 5.7 & -3.114 & 0.242 & -17.8 \\ 
				$\beta_{x_1}$ & -0.50 & -0.491 & 0.088 & -1.9 & -0.313 & 0.066 & -37.4 & -0.499 & 0.093 & -0.2 \\ 
				$\beta_{x_2}$ & 0.40 & 0.390 & 0.122 & -2.5 & 0.520 & 0.098 & 29.9 & 0.405 & 0.116 & 1.3 \\ 
				$\beta_{x_3}$ & 0.30 & 0.314 & 0.136 & 4.5 & 0.482 & 0.089 & 60.7 & 0.303 & 0.103 & 0.9 \\ 
				$\beta_{x_4}$ & 0.65 & 0.668 & 0.137 & 2.7 & 0.674 & 0.084 & 3.6 & 0.651 & 0.145 & 0.1 \\ 
				$\beta_{z^c}$ & 0.90 & 0.910 & 0.069 & 1.1 & 0.901 & 0.056 & 0.1 & 0.906 & 0.057 & 0.7 \\     \midrule 
				$\tau_0$ & -2.00 & -2.033 & 0.031 & 1.7 & -2.058 & 0.042 & 2.9 & -2.001 & 0.044 & 0.0 \\ 
				$\tau_1$ & 0.10 & 0.103 & 0.014 & 3.2 & 0.112 & 0.017 & 12.3 & 0.100 & 0.018 & -0.1 \\ 
				$\tau_2$ & -0.10 & -0.101 & 0.019 & 1.3 & -0.092 & 0.020 & -8.2 & -0.100 & 0.021 & -0.2 \\ 
				$\tau_3$ & 0.10 & 0.091 & 0.024 & -9.3 & 0.109 & 0.020 & 9.1 & 0.101 & 0.021 & 0.6 \\ 
				$\tau_4$ & 0.10 & 0.084 & 0.029 & -15.9 & 0.093 & 0.029 & -6.5 & 0.100 & 0.031 & -0.1 \\ 
				$\sigma^2$ & 0.60 & 0.582 & 0.010 & -3.0 & 0.587 & 0.009 & -2.1 & 0.599 & 0.010 & -0.2 \\   \bottomrule
			\end{tabular}
		\end{center}
	\end{table}

\begin{table}[h]
		\begin{center}
			\caption{Estimation Results for Scenarios 3 with Propensity Scores Estimated Using $\vec{X}$ only and an Effect Size of 0.1, 0.5, and 0.9 for the Additional Predictor $Z^c$}
			\begin{tabular}{lrrlr|rlr|rlr}
				\toprule
				&           & \multicolumn{6}{c|}{CML} & \multicolumn{3}{c}{ ML }  \\ \cline{3-8} \cline{9-11}
				&	        &  \multicolumn{3}{c}{PSM} & \multicolumn{3}{c|}{RS}  & \multicolumn{3}{c}{RS} \\ \midrule
				& True & Estimate & SE  & \%Diff  & Estimate & SE & \%Diff & Estimate & SE & \%Diff \\ \midrule
				\multicolumn{11}{l}{\textit{Setting 1: Effect size of 0.1 for $Z^c$}} \\
				\addlinespace[2pt]
				$\beta_0$ & -2.39 & -2.533 & 0.197 & 6.0 & -1.988 & 0.225 & -16.8 & -3.403 & 0.390 & 42.4 \\ 
				$\beta_{x_1}$ & -0.50 & -0.493 & 0.048 & -1.3 & -0.659 & 0.062 & 31.7 & -0.598 & 0.147 & 19.7 \\ 
				$\beta_{x_2}$ & 0.40 & 0.400 & 0.151 & 0.1 & 0.184 & 0.151 & -54.1 & 0.478 & 0.202 & 19.6 \\ 
				$\beta_{x_3}$ & 0.30 & 0.278 & 0.168 & -7.2 & -0.087 & 0.155 & -129.0 & 0.352 & 0.179 & 17.5 \\ 
				$\beta_{x_4}$ & 0.65 & 0.632 & 0.118 & -2.8 & 0.621 & 0.170 & -4.4 & 0.787 & 0.225 & 21.0 \\ 
				$\beta_{z^c}$ & {\bf 0.10} & 0.113 & 0.089 & 13.1 & 0.113 & 0.094 & 12.7 & 0.115 & 0.095 & 15.4 \\    \cmidrule{2-11}
				$\tau_0$ & -2.00 & -1.997 & 0.032 & -0.2 & -1.992 & 0.043 & -0.4 & -1.998 & 0.043 & -0.1 \\   
				$\tau_1$ & 0.10 & 0.100 & 0.015 & -0.4 & 0.098 & 0.018 & -2.0 & 0.099 & 0.017 & -0.7 \\ 
				$\tau_2$ & -0.10 & -0.101 & 0.021 & 0.6 & -0.102 & 0.021 & 1.5 & -0.101 & 0.021 & 0.7 \\ 
				$\tau_3$ & 0.10 & 0.102 & 0.026 & 2.1 & 0.100 & 0.021 & -0.4 & 0.101 & 0.021 & 0.9 \\ 
				$\tau_4$ & 0.10 & 0.103 & 0.032 & 3.2 & 0.100 & 0.031 & 0.1 & 0.099 & 0.031 & -0.8 \\ 
				$\sigma^2$ & 0.60 & 0.600 & 0.010 & 0.1 & 0.601 & 0.010 & 0.1 & 0.600 & 0.009 & <0.1 \\   \midrule
				\multicolumn{11}{l}{\textit{Setting 2: Effect size of 0.5 for $Z^c$}} \\
				\addlinespace[2pt]
				$\beta_0$ & -3.02 & -3.355 & 0.210 & 11.1 & -2.779 & 0.228 & -8.0 & -4.145 & 0.415 & 37.3 \\ 
				$\beta_{x_1}$ & -0.50 & -0.536 & 0.061 & 7.3 & -0.751 & 0.098 & 50.1 & -0.610 & 0.154 & 21.9 \\ 
				$\beta_{x_2}$ & 0.40 & 0.449 & 0.136 & 12.3 & 0.261 & 0.139 & -34.8 & 0.482 & 0.186 & 20.6 \\ 
				$\beta_{x_3}$ & 0.30 & 0.264 & 0.163 & -12.2 & -0.050 & 0.135 & -116.7 & 0.350 & 0.171 & 16.7 \\ 
				$\beta_{x_4}$ & 0.65 & 0.613 & 0.105 & -5.7 & 0.590 & 0.140 & -9.2 & 0.774 & 0.210 & 19.1 \\ 
				$\beta_{z^c}$ & {\bf 0.50} & 0.595 & 0.071 & 19.0 & 0.592 & 0.068 & 18.4 & 0.604 & 0.069 & 20.8 \\   \cmidrule{2-11}
				$\tau_0$ & -2.00 & -1.982 & 0.033 & -0.9 & -1.963 & 0.047 & -1.8 & -2.000 & 0.046 & <0.1 \\ 
				$\tau_1$ & 0.10 & 0.099 & 0.015 & -1.2 & 0.093 & 0.019 & -7.5 & 0.100 & 0.019 & 0.3 \\ 
				$\tau_2$ & -0.10 & -0.099 & 0.021 & -1.5 & -0.105 & 0.022 & 5.2 & -0.100 & 0.021 & 0.4 \\ 
				$\tau_3$ & 0.10 & 0.107 & 0.026 & 6.9 & 0.093 & 0.021 & -7.2 & 0.100 & 0.021 & 0.4 \\ 
				$\tau_4$ & 0.10 & 0.108 & 0.032 & 8.1 & 0.102 & 0.032 & 2.1 & 0.100 & 0.031 & 0.1 \\ 
				$\sigma^2$ & 0.60 & 0.611 & 0.011 & 1.8 & 0.607 & 0.010 & 1.2 & 0.599 & 0.010 & -0.1 \\   \midrule 
				\multicolumn{11}{l}{\textit{Setting 3: Effect size of 0.9 for $Z^c$}} \\
				\addlinespace[2pt]
				$\beta_0$ & -3.79 & -4.386 & 0.287 & 15.7 & -3.884 & 0.316 & 2.5 & -5.131 & 0.453 & 35.4 \\ 
				$\beta_{x_1}$ & -0.50 & -0.602 & 0.096 & 20.4 & -0.825 & 0.105 & 65.0 & -0.602 & 0.160 & 20.4 \\ 
				$\beta_{x_2}$ & 0.40 & 0.474 & 0.147 & 18.5 & 0.265 & 0.155 & -33.7 & 0.484 & 0.194 & 21.0 \\ 
				$\beta_{x_3}$ & 0.30 & 0.271 & 0.149 & -9.8 & 0.089 & 0.138 & -70.3 & 0.363 & 0.163 & 21.0 \\ 
				$\beta_{x_4}$ & 0.65 & 0.629 & 0.115 & -3.2 & 0.665 & 0.117 & 2.2 & 0.789 & 0.206 & 21.3 \\ 
				$\beta_{z^c}$ & {\bf 0.90} & 1.073 & 0.079 & 19.2 & 1.087 & 0.084 & 20.8 & 1.099 & 0.085 & 22.2 \\  \cmidrule{2-11}
				$\tau_0$ & -2.00 & -1.972 & 0.032 & -1.4 & -1.942 & 0.044 & -2.9 & -2.001 & 0.043 & 0.1 \\ 
				$\tau_1$ & 0.10 & 0.098 & 0.015 & -2.4 & 0.087 & 0.017 & -13.0 & 0.100 & 0.018 & 0.3 \\ 
				$\tau_2$ & -0.10 & -0.099 & 0.022 & -1.2 & -0.111 & 0.021 & 11.2 & -0.100 & 0.021 & 0.3 \\ 
				$\tau_3$ & 0.10 & 0.106 & 0.025 & 6.0 & 0.091 & 0.020 & -9.0 & 0.101 & 0.020 & 0.8 \\ 
				$\tau_4$ & 0.10 & 0.106 & 0.030 & 6.5 & 0.101 & 0.029 & 1.1 & 0.100 & 0.030 & -0.3 \\ 
				$\sigma^2$ & 0.60 & 0.617 & 0.010 & 2.8 & 0.611 & 0.010 & 1.8 & 0.599 & 0.010 & -0.2 \\      \bottomrule
			\end{tabular}
		\end{center}
	\end{table}

	\begin{table}[h]
		\begin{center}
			\caption{Estimation Results for Scenarios 3 with Propensity Scores Estimated Using Both $Y$ and $\vec{X}$ and an Effect Size of 0.1, 0.5, and 0.9 for the Additional Predictor $Z^c$}
			\begin{tabular}{lrrlr|rlr|rlr}
				\toprule
				&           & \multicolumn{6}{c|}{CML} & \multicolumn{3}{c}{ ML }  \\ \cline{3-8} \cline{9-11}
				&	        &  \multicolumn{3}{c}{PSM} & \multicolumn{3}{c|}{RS}  & \multicolumn{3}{c}{RS} \\ \midrule
				& True & Estimate & SE  & \%Diff  & Estimate & SE & \%Diff & Estimate & SE & \%Diff \\ \midrule
				\multicolumn{11}{l}{\textit{Setting 1: Effect size of 0.1 for $Z^c$}} \\
				\addlinespace[2pt]
				$\beta_0$ & -2.39 & -2.520 & 0.176 & 5.4 & -1.988 & 0.225 & -16.8 & -3.403 & 0.390 & 42.4 \\ 
				$\beta_{x_1}$ & -0.50 & -0.494 & 0.062 & -1.1 & -0.659 & 0.062 & 31.7 & -0.598 & 0.147 & 19.7 \\ 
				$\beta_{x_2}$ & 0.40 & 0.465 & 0.110 & 16.3 & 0.184 & 0.151 & -54.1 & 0.478 & 0.202 & 19.6 \\ 
				$\beta_{x_3}$ & 0.30 & 0.336 & 0.128 & 12.1 & -0.087 & 0.155 & -129.0 & 0.352 & 0.179 & 17.5 \\ 
				$\beta_{x_4}$ & 0.65 & 0.634 & 0.126 & -2.4 & 0.621 & 0.170 & -4.4 & 0.787 & 0.225 & 21.0 \\ 
				$\beta_{z^c}$ & {\bf 0.10} & 0.116 & 0.061 & 16.4 & 0.113 & 0.094 & 12.7 & 0.115 & 0.095 & 15.4 \\    \cmidrule{2-11}
				$\tau_0$ & -2.00 & -1.997 & 0.032 & -0.2 & -1.992 & 0.043 & -0.4 & -1.998 & 0.043 & -0.1 \\  
				$\tau_1$ & 0.10 & 0.100 & 0.015 & -0.5 & 0.098 & 0.018 & -2.0 & 0.099 & 0.017 & -0.7 \\ 
				$\tau_2$ & -0.10 & -0.100 & 0.021 & -0.3 & -0.102 & 0.021 & 1.5 & -0.101 & 0.021 & 0.7 \\ 
				$\tau_3$ & 0.10 & 0.104 & 0.026 & 3.8 & 0.100 & 0.021 & -0.4 & 0.101 & 0.021 & 0.9 \\ 
				$\tau_4$ & 0.10 & 0.104 & 0.032 & 3.6 & 0.100 & 0.031 & 0.1 & 0.099 & 0.031 & -0.8 \\ 
				$\sigma^2$ & 0.60 & 0.601 & 0.010 & 0.1 & 0.601 & 0.010 & 0.1 & 0.600 & 0.009 & <0.1 \\    \midrule
				\multicolumn{11}{l}{\textit{Setting 2: Effect size of 0.5 for $Z^c$}} \\
				\addlinespace[2pt]
				$\beta_0$ & -3.02 & -3.337 & 0.193 & 10.5 & -2.779 & 0.228 & -8.0 & -4.145 & 0.415 & 37.3 \\ 
				$\beta_{x_1}$ & -0.50 & -0.537 & 0.078 & 7.4 & -0.751 & 0.098 & 50.1 & -0.610 & 0.154 & 21.9 \\ 
				$\beta_{x_2}$ & 0.40 & 0.486 & 0.117 & 21.4 & 0.261 & 0.139 & -34.8 & 0.482 & 0.186 & 20.6 \\ 
				$\beta_{x_3}$ & 0.30 & 0.307 & 0.129 & 2.2 & -0.050 & 0.135 & -116.7 & 0.350 & 0.171 & 16.7 \\ 
				$\beta_{x_4}$ & 0.65 & 0.629 & 0.141 & -3.2 & 0.590 & 0.140 & -9.2 & 0.774 & 0.210 & 19.1 \\ 
				$\beta_{z^c}$ & {\bf 0.50} & 0.605 & 0.055 & 21.0 & 0.592 & 0.068 & 18.4 & 0.604 & 0.069 & 20.8 \\    \cmidrule{2-11}
				$\tau_0$ & -2.00 & -1.980 & 0.032 & -1.0 & -1.963 & 0.047 & -1.8 & -2.000 & 0.046 & <0.1 \\ 
				$\tau_1$ & 0.10 & 0.099 & 0.015 & -1.1 & 0.093 & 0.019 & -7.5 & 0.100 & 0.019 & 0.3 \\ 
				$\tau_2$ & -0.10 & -0.097 & 0.021 & -2.7 & -0.105 & 0.022 & 5.2 & -0.100 & 0.021 & 0.4 \\ 
				$\tau_3$ & 0.10 & 0.111 & 0.026 & 10.8 & 0.093 & 0.021 & -7.2 & 0.100 & 0.021 & 0.4 \\ 
				$\tau_4$ & 0.10 & 0.110 & 0.033 & 10.5 & 0.102 & 0.032 & 2.1 & 0.100 & 0.031 & 0.1 \\ 
				$\sigma^2$ & 0.60 & 0.614 & 0.010 & 2.4 & 0.607 & 0.010 & 1.2 & 0.599 & 0.010 & -0.1 \\    \midrule 
				\multicolumn{11}{l}{\textit{Setting 3: Effect size of 0.9 for $Z^c$}} \\
				\addlinespace[2pt]
				$\beta_0$ & -3.79 & -4.400 & 0.255 & 16.1 & -3.884 & 0.316 & 2.5 & -5.131 & 0.453 & 35.4 \\ 
				$\beta_{x_1}$ & -0.50 & -0.595 & 0.097 & 19.1 & -0.825 & 0.105 & 65.0 & -0.602 & 0.160 & 20.4 \\ 
				$\beta_{x_2}$ & 0.40 & 0.510 & 0.139 & 27.6 & 0.265 & 0.155 & -33.7 & 0.484 & 0.194 & 21.0 \\ 
				$\beta_{x_3}$ & 0.30 & 0.282 & 0.145 & -5.9 & 0.089 & 0.138 & -70.3 & 0.363 & 0.163 & 21.0 \\ 
				$\beta_{x_4}$ & 0.65 & 0.671 & 0.152 & 3.3 & 0.665 & 0.117 & 2.2 & 0.789 & 0.206 & 21.3 \\ 
				$\beta_{z^c}$ & {\bf 0.90} & 1.086 & 0.069 & 20.6 & 1.087 & 0.084 & 20.8 & 1.099 & 0.085 & 22.2 \\  \cmidrule{2-11}
				$\tau_0$ & -2.00 & -1.969 & 0.032 & -1.6 & -1.942 & 0.044 & -2.9 & -2.001 & 0.043 & 0.1 \\ 
				$\tau_1$ & 0.10 & 0.099 & 0.015 & -1.2 & 0.087 & 0.017 & -13.0 & 0.100 & 0.018 & 0.3 \\ 
				$\tau_2$ & -0.10 & -0.097 & 0.021 & -3.1 & -0.111 & 0.021 & 11.2 & -0.100 & 0.021 & 0.3 \\ 
				$\tau_3$ & 0.10 & 0.108 & 0.026 & 8.1 & 0.091 & 0.020 & -9.0 & 0.101 & 0.020 & 0.8 \\ 
				$\tau_4$ & 0.10 & 0.111 & 0.031 & 10.9 & 0.101 & 0.029 & 1.1 & 0.100 & 0.030 & -0.3 \\ 
				$\sigma^2$ & 0.60 & 0.623 & 0.010 & 3.8 & 0.611 & 0.010 & 1.8 & 0.599 & 0.010 & -0.2 \\     \bottomrule
			\end{tabular}
		\end{center}
\end{table}

\end{document}